\documentclass[10pt]{article} 
\usepackage[preprint]{tmlr}

\makeatletter
\if@preprint
  \renewcommand{\headrulewidth}{0pt}
  \usepackage{newtxtext}
  \usepackage{newtxmath}
  \def\@startauthor{\noindent\begin{minipage}[t]{0.5\textwidth}\centering\normalsize\bf}
  \def\@endauthor{\end{minipage}}
  \def\AND{\@endauthor\@startauthor}
  \def\name{\large\bf}
\fi
\makeatother

\usepackage{hyperref}
\usepackage{url}
\usepackage{booktabs}
\usepackage{multirow}
\usepackage{graphicx}
\usepackage{pifont}
\usepackage{placeins}
\usepackage{needspace}
\usepackage{enumitem}
\newcommand{\cmark}{\ding{51}}

\makeatletter
\if@preprint
  \title{\centering Estimating LLM Serving Latency\\ Near and Beyond the Training Data}
\else
  \title{Estimating LLM Serving Latency\\ Near and Beyond the Training Data}
\fi
\makeatother

\author{\name Yasmin Moslem\vspace{3pt} \\
      \addr School of Computer Science \& Statistics \\
      Trinity College Dublin \\
      Dublin, Ireland \\
      research@yasmin.ie
      \AND
      \name John D. Kelleher\vspace{3pt} \\
      \addr School of Computer Science \& Statistics \\
      Trinity College Dublin \\
      Dublin, Ireland \\
      john.kelleher@tcd.ie
      }

\def\month{MM}  
\def\year{YYYY} 
\def\openreview{\url{https://openreview.net/forum?id=XXXX}} 

\begin{document}

\maketitle
\suppressfloats[t]

\begin{abstract}
Choosing hardware for serving a large language model (LLM) requires latency estimates for GPUs and models that have not been measured. In this work, we investigate how the error of such estimates changes when the GPU, the model, or the deployment's configuration differs from the training data, and how much one measured run on the target GPU improves them. We predict time per output token (TPOT) with a roofline bound computed from public specifications and with learned corrections to it. We hold out GPUs, GPU families, models, and attention designs from 3,286 runs of the public InferenceX benchmark. We then test the methods blind on five batches of our own measurements on eleven GPUs, released as ServeRoofline-Bench. Near the training data, the learned methods have median TPOT errors of 11.7 to 12.4\%, against 68.5\% for the bound. On our runs, corrections trained on InferenceX alone overestimate latency on about nine runs in ten. Most InferenceX runs serve large models on four or eight GPUs and stay far below the bound, while most of ours use one or two GPUs and come close to it. Adding 530 of our runs to the InferenceX training data reduces the correction's median error from 63.0\% to 11.5\% on three GPUs absent from all training data, with models that are in our training runs. Scored on held-out InferenceX runs, the same addition significantly lowers the error at three of the six hold-out levels and raises it by 2.7 points at one. With one short run on the target GPU, rescaling the bound gives a median error below 7\% in every blind test on NVIDIA GPUs, and 21.7 to 23.3\% on AMD MI350X. On our NVIDIA runs, a correction trained on similar runs has a lower median error than the bound alone in every blind test where it was scored. We also release ServeRoofline, a tool that estimates TPOT before a deployment is measured, with or without one run on the target GPU.
\end{abstract}

\section{Introduction}
Self-hosting an open-weight large language model (LLM), rather than calling a provider's API, means sizing the deployment in advance. Sizing it requires knowing how fast the model will run on each candidate GPU. Measuring every
combination of model and GPU means renting or buying the hardware. Many new models and GPUs have no public measurements. Published studies suggest that public specifications can fill this gap
\citep{fadelargerich2026wattgpu,yao2026kernelsight,lee2025neusight,zhang2026pipeweave}. Before relying on an estimate from specifications, a practitioner needs to know how its error changes on unseen GPUs and models, and whether it holds on hardware absent from its training data.

Serving an LLM has two phases. Prefill processes all prompt tokens in parallel and
fills the key-value (KV) cache, which stores the attention keys and values of earlier tokens so that later decode steps do not
recompute them. Decode then produces one token per step for each running
request, reading the cache and the weights. Time per output token (TPOT), the measured time between consecutive output tokens of a request, depends on the duration of the decode step and on the delay added by prompts prefilled between steps.

The roofline model \citep{williams2009roofline} bounds a computation by the
slower of two limits, a compute roof at peak speed and a memory roof at peak bandwidth. LLM decode is usually bound by memory, since each step reads the weights and part of the cache. Prefill applies the weights to many prompt tokens at once, so it is usually bound by compute. We define the \emph{roofline TPOT} as the time of the fastest possible decode step plus the time of communication and prefill between steps. As it needs only specifications, the roofline TPOT applies to any GPU and model whose specifications are public and whose attention design our roofline model covers. Real systems are slower because of scheduling, kernel launches and other overheads, so the roofline TPOT is a bound rather than an estimate. Every fitted method we compare learns this gap from its training data. In what follows, \emph{roofline} means the bound itself. Our two main methods build on the roofline TPOT. The \emph{calibrated roofline} fits efficiency factors inside it (Section~\ref{sec:method}), and the \emph{correction hybrid} approach rescales it by a factor learned from measured runs. We compare them with four other methods of our own, including gradient boosting and a direct hybrid, and with published baselines, including WattGPU and GenZ.

We measure how the error of these methods grows as the target moves away from the training data, first in cross-validation on 3,286 public benchmark runs from InferenceX and then on new measurements of our own, each batch scored by methods not trained on it, which we release as ServeRoofline-Bench. The best method depends on what the target has that the training data lack, and the ranking from one held-out split does not carry over to the others, so we give guidance on which method to use for each kind of target.

Targets can differ from the training data in two ways. The first is what is unseen in training: a GPU, a GPU family, a hardware generation, a model or an attention design (Section~\ref{sec:evaluation}). The second is how the deployment is configured: the number of GPUs a model is split across, the size of the model, the class of GPU, and the engine and its kernels.

The errors of the fitted methods vary with how close a deployment runs to its roofline TPOT. We call this closeness the \emph{share of the bound}, a run's roofline TPOT divided by its measured TPOT. A run at the bound has a share of 100\%. The share of the bound generalises the model bandwidth utilization (MBU) of \citet{agarwal2023inference}, the ratio of achieved to peak memory bandwidth in decode. It also covers compute-bound steps, communication and prefill between steps, and counts only the experts that a step reads. Our runs come closer to the bound than the InferenceX runs, and methods trained on InferenceX overestimate their latency (Figure~\ref{fig:main}). One short measured run on the target GPU, or training on runs of similar deployments, removes most of that error. Our contributions are the following:
\begin{figure}[t]
\begin{center}
\includegraphics[width=\linewidth]{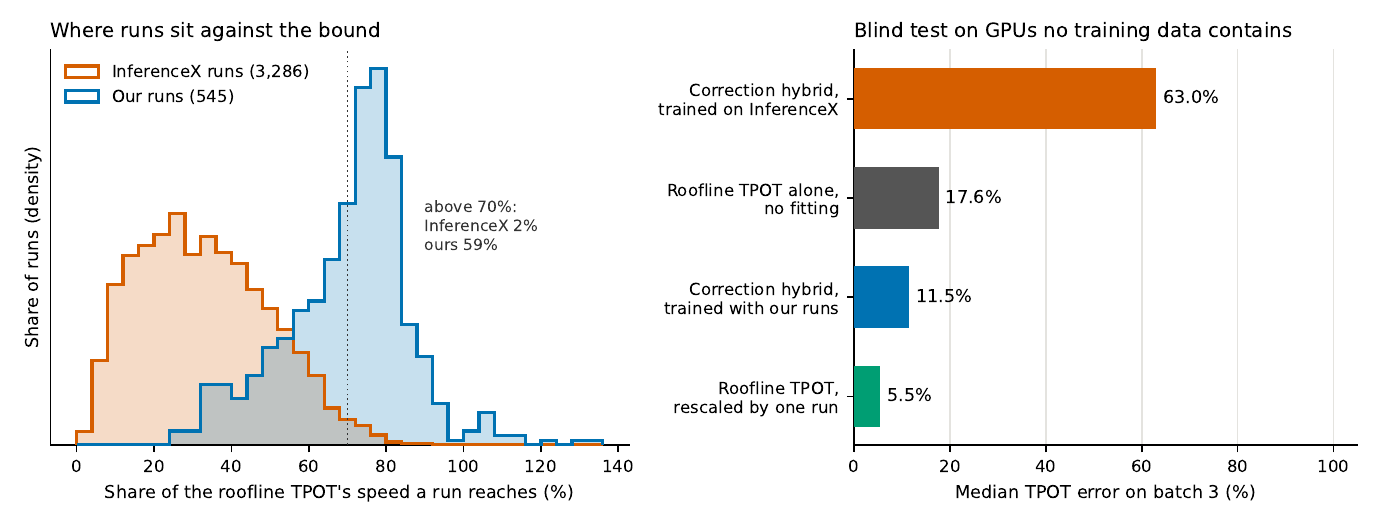}
\end{center}
\caption{\textbf{Our runs come closer to the bound, and estimates trained on InferenceX overestimate their latency.} The left panel shows how close each run comes to its roofline TPOT, as the share of the bound, for the 3,286 InferenceX training runs and the 545 main runs of batches 1 to 3, without the later 1k/8k runs of batch 1. Only 2\% of InferenceX runs exceed 70\%, against 59\% of ours. The right panel shows the median TPOT error on the 45 check runs of batch 3, on GPUs absent from all training data. The correction hybrid trained on InferenceX has a median error of 63.0\% and overestimates latency on 96\% of runs. Adding batches 1 and 2 of ServeRoofline-Bench to its training data cuts the error to 11.5\%. The roofline TPOT alone gives 17.6\%, and the roofline TPOT rescaled by one measured run on the target GPU gives 5.5\%. On InferenceX in cross-validation, with one GPU held out, the hybrid trained with batches 1 and 2 has a median error of 11.3\%, against 68.5\% for the roofline TPOT alone (Table~\ref{tab:main}).}\label{fig:main}
\end{figure}

\begin{enumerate}
\item A protocol that measures how prediction error grows as the target moves away from the training data. It holds out data at six levels, from one GPU to a GPU family and an attention design together, on 3,286 InferenceX runs across two vendors and four engines, and then tests the methods blind on five batches of new measurements.
\item A roofline model of TPOT covering eight attention designs and Mamba-2 hybrids, mixture-of-experts and parallel layouts, and prefill between decode steps, on which five of our six methods build.
\item Guidance on choosing an estimate. Near the training data, the correction hybrid is more accurate than the calibrated roofline and comparable to gradient boosting, which learns TPOT without the roofline. Across vendors, it names the faster of two GPUs at least as often as the calibrated roofline, and more often than the spec-sheet rule, which prefers the deployment with more memory bandwidth. Further from the training data, on the new NVIDIA GPUs we tested, adding measurements of similar deployments to training, or rescaling the roofline TPOT by one run on the target GPU, removes most of the error of corrections trained on InferenceX alone.
\item ServeRoofline-Bench\footnote{\url{https://hf.co/collections/ymoslem/serveroofline}}, 866 measured runs on eleven GPUs from two vendors, with train and test splits. Most runs are of deployments that InferenceX lacks, and each of the 150,536 requests of these runs keeps the timing of every token. We also release ServeRoofline-InferenceX-Audit, the audited settings of the InferenceX runs; ServeRoofline-Predictions, the predictions of our methods; and ServeRoofline\footnote{\url{https://github.com/ymoslem/ServeRoofline}}, a tool built on our methods (Sections~\ref{sec:datasets} and~\ref{sec:tool}), so that others can score a new estimator under the same protocol.
\end{enumerate}

\section{Related work}
Performance prediction without access to the target hardware predates LLM serving. \citet{williams2009roofline} proposed the Roofline model, which bounds the attainable performance of a kernel by the lower of two limits. One is the processor's peak compute rate, and the other is its memory bandwidth times the kernel's operational intensity, the floating-point operations per byte of memory traffic. LLM serving differs from such kernels in three ways: batch composition changes at every decode step, the KV cache grows with each generated token, and prefill and decode share the same GPU.

\paragraph{Simulators.} Simulators predict end-to-end serving metrics, such as latency and throughput, by replaying requests through a model of the serving system. Vidur \citep{agrawal2024vidur} models the runtime of LLM operators by combining profiling with predictive modelling, and its search tool uses the simulator to find cost-effective deployment configurations. LLMServingSim \citep{cho2024llmservingsim} simulates serving one iteration at a time, and lets users plug in accelerator simulators to study heterogeneous hardware. Frontier \citep{feng2026frontier} is a discrete-event simulator that also covers disaggregated serving and runtime optimisations such as CUDA graphs and speculative decoding. BLIS \citep{guhathakurta2026blis} simulates a vLLM server step by step to plan deployments, pricing each step with roofline terms scaled by coefficients fitted on H100 runs, close to our calibrated roofline. It is tested on new models on three NVIDIA GPUs, while we test our estimates at six hold-out levels, from one held-out GPU to a new GPU family and attention design together, and on new hardware of two vendors, absent from all training data. We instead predict median TPOT from public specifications, either with no measurement on the target GPU or with one measured run.

\paragraph{Roofline-based methods.} GenZ \citep{bambhaniya2024genz} estimates LLM inference performance with a roofline scaled by efficiency factors. \citet{imai2024roofline} use roofline estimates as features in a regression fitted on one A100 GPU. The roofline features improve accuracy when the regression is trained and tested on the same LLM. KernelSight-LM \citep{yao2026kernelsight} scales a kernel-level roofline by a learned efficiency, and forecasts a newer GPU generation. Its authors name the transfer of its attention efficiency across GPU generations as the main open problem, and propose calibrating each architecture once. Our newer-generation hold-out level (Section~\ref{sec:evaluation}) measures this transfer for a whole decode step. At this level, one measured run on the target GPU cuts the calibrated roofline's error by more than half (Table~\ref{tab:fewshot}). PipeWeave \citep{zhang2026pipeweave} predicts each kernel's efficiency with a small network on analytical features, and divides the kernel's theoretical time by this efficiency. It is evaluated on eleven NVIDIA GPUs, five of them held out. Our correction hybrid also multiplies a roofline time by a learned factor, but for a whole decode step rather than for each kernel. Since several of these methods scale a roofline by a learned efficiency, we test how far such corrections transfer.

\paragraph{Measuring on the target.} AIConfigurator \citep{xu2026aiconfigurator} benchmarks operators such as matrix multiplication, attention and communication on the target GPU and assembles them into end-to-end estimates, with roofline bounds for operators it has not profiled. ROCm InferaSim \citep{raina2026inferasim} measures engine step times once on the target GPU. With scaling laws and a simulator, it then predicts other deployments that use the same kernels on that GPU, such as wider parallelism, longer contexts and higher load. It is evaluated on the MI355X. KernelScale \citep{zhang2026kernelscale} fits scaling laws for kernel families shared across GPUs and models, and calibrates each deployment with a few measured configurations. On three NVIDIA GPUs, one measurement on an unseen GPU or model cuts KernelScale's error by more than half. Our one-run setting follows the same idea with a single benchmark run, tested blind on GPUs that no training data contains.

\paragraph{Learned prediction on unseen targets.} WattGPU \citep{fadelargerich2026wattgpu} fits XGBoost on public specifications to predict the latency and power of dense models on a single GPU, holding out one GPU or one model at a time. Its authors leave mixture-of-experts and quantised models to future work. Most of the InferenceX runs we use serve mixture-of-experts models with weights in FP8, FP4 or INT4, and of the 866 measured runs in ServeRoofline-Bench, 161 serve mixture-of-experts models and 91 serve FP8 weights. WattGPU's features include roofline terms, as in our direct hybrid, and its uncalibrated roofline baseline ranks unseen GPUs as well as or better than XGBoost. NeuSight \citep{lee2025neusight} predicts the utilisation of each kernel's tiles with a small network bounded by performance laws, and forecasts
unseen GPUs; for LLMs it predicts the time to the first token, not TPOT. It trains on NVIDIA and AMD GPUs together and predicts held-out GPUs of both vendors, including GPT-3 on H100 with neither in training. OmniPilot \citep{balamurugan2026omnipilot} reports that its throughput error grows several-fold when a model family absent from its training data is held out, and that its conformal intervals cover none of the points beyond its measured range.

\section{Data}
We use three sources of data. Public InferenceX runs train and cross-validate every method (Section~\ref{sec:inferencex}). Our own measurements, released as ServeRoofline-Bench (Section~\ref{sec:datasets}), were collected in five batches, mostly on GPUs and models absent from InferenceX. Batches 1 and 2 test the methods trained on InferenceX. They then join the training data, the methods are refitted from scratch, and batches 3 to 5 test both fits. We also test on a subset of Watt Counts \citep{fadelargerich2026wattcounts}, another kind of deployment, with one request at a time on one GPU.

\subsection{InferenceX benchmark}\label{sec:inferencex}
We use the public InferenceX benchmark\footnote{\url{https://inferencex.semianalysis.com/}}, as saved on 2026-10-28. We keep single-node, single-turn runs without speculative decoding, on the models, GPUs and serving engines of Table~\ref{tab:data}. The target is median TPOT. In this data, end-to-end latency is set by TPOT, since first-token time is a median of 1.1\% of end-to-end latency across the 3,286 runs we use, and exceeds 10\% only in 113 overloaded runs. The 99th percentile of TPOT stays close to the median, with a median ratio of 1.05 and a log correlation of 0.987. Prompts and outputs are about 1,000 or 8,000 tokens each, in the combinations 1k/1k, 1k/8k and 8k/1k. Every row of the snapshot is accounted for, each under the first reason it is not used (Table~\ref{tab:rows} in Appendix~\ref{app:datasets}). Settings alone decide these exclusions.

\begin{table}[htb]
\caption{\textbf{InferenceX data.} Models, GPUs and serving engines of the 3,286 InferenceX runs we use.}\label{tab:data}
\begin{center}
\begin{tabular}{ll}
\toprule
\textbf{Group} & \textbf{Members} \\
\midrule
Dense, grouped-query (Dense) & Llama 3.3 70B \citep{dubey2024llama3} \\
Latent attention (MLA) & DeepSeek-R1 \citep{guo2025deepseekr1}, Kimi-K2.5 \citep{kimiteam2026kimik25} \\
Grouped-query attention (GQA) & MiniMax-M2.5 \citep{chen2026minimaxm2} \\
Sliding window (Sliding) & gpt-oss-120b \citep{openai2025gptoss} \\
Sparse attention (Sparse) & GLM-5, GLM-5.1 \citep{glm5team2026glm5} \\
Index-based sparse attention (Index) & MiniMax-M3 \citep{lai2026minimaxsparse} \\
Linear attention (Linear) & Qwen3.5-397B \citep{qwenteam2026qwen35} \\
Compressed attention (Compressed) & DeepSeek-V4-Pro \citep{deepseekai2026deepseekv4} \\
\midrule
NVIDIA GPUs & H100 SXM, H200 SXM, B200, B300 \\
AMD GPUs & MI300X, MI325X, MI355X \\
\midrule
Serving engines & vLLM, SGLang, TensorRT-LLM, ATOM \\
\bottomrule
\end{tabular}
\end{center}
\end{table}

\paragraph{Recipe audit.} Each run records the commit of the benchmark code that produced it.
We traced runs to the recipe at that commit and read their memory fraction, cache precision,
running cap and parallel layout. Where a recipe does not survive at the commit, we read the
settings from the server logs. No analysis used measured results to set these values. Benchmark labels do not always match the executed configuration. For example, DeepSeek-V4-Pro runs labelled FP8
keep their experts as packed 4-bit values, and we label each run by what it used.

\subsection{ServeRoofline datasets}\label{sec:datasets}
We release two datasets of measurements and settings, ServeRoofline-Bench\footnote{\url{https://hf.co/datasets/ymoslem/ServeRoofline-Bench}} and ServeRoofline-InferenceX-Audit\footnote{\url{https://hf.co/datasets/ymoslem/ServeRoofline-InferenceX-Audit}}, to evaluate latency estimators on deployments absent from public benchmarks, and to let researchers and practitioners reproduce or extend our evaluation without repeating the recipe audit.
ServeRoofline-Bench holds 866 measured runs of 13 models on ten NVIDIA GPUs and one AMD GPU, with a train split and a test split for latency estimators. The runs are served with vLLM 0.32.0, and those of batch 5 also with SGLang 0.5.22.
ServeRoofline-InferenceX-Audit records the configuration that each InferenceX run in this study executed.
The predictions of our methods for both are released separately, as ServeRoofline-Predictions\footnote{\url{https://hf.co/datasets/ymoslem/ServeRoofline-Predictions}}.
For every GPU, GPU count and model, the 1k/1k run at concurrency 8 and the 8k/1k run at concurrency 64 serve as the calibration runs of the one-run and two-run settings, and ServeRoofline-Predictions marks them for batches 2 to 5. The tables in each dataset are listed in Table~\ref{tab:datasets}.
We also release ServeRoofline, a tool that applies our methods to a model and GPU that have not been measured (Section~\ref{sec:tool}).

\begin{table}[htb]
\caption{\textbf{Released datasets.} Tables in each dataset, with their row counts. ServeRoofline-Bench holds our own measurements, ServeRoofline-InferenceX-Audit holds audited settings for the InferenceX runs we use, and ServeRoofline-Predictions holds the predictions of every method, none trained on the batch it scores.
}\label{tab:datasets}
\begin{center}
\begin{tabular}{llr}
\toprule
\textbf{Dataset} & \textbf{Table} & \textbf{Rows} \\
\midrule
ServeRoofline-Bench & Runs, with settings, batch, split and flags & 1,087 \\
 & \quad measured, repeat and warm-up & 866, 105, 116 \\
 & Requests of all runs, with per-token timing & 167,088 \\
\midrule
ServeRoofline-InferenceX-Audit & Runs, with audited settings and a hash & 3,286 \\
\midrule
ServeRoofline-Predictions & Every method, ServeRoofline-Bench runs & 789 \\
 & Held-out predictions, InferenceX runs & 18,618 \\
\bottomrule
\end{tabular}
\end{center}
\end{table}

\paragraph{Batches.} ServeRoofline-Bench grew in five batches (Table~\ref{tab:batches}), and each batch enters training only after it has been scored. Each batch is therefore scored only by methods that were not trained on it. Batches 1 and 2 form the train split, and batches 3 to 5 the test split, which is reserved for scoring. Reference runs of six models on A100 and RTX PRO 6000, measured alongside batch 3, join the train split without being scored. The methods we train with ServeRoofline-Bench were fitted before the reference runs, so they use batches 1 and 2 only. Each batch, the audit dataset and the intended use are described in Appendix~\ref{app:datasets}.

\begin{table}[htb]
\caption{\textbf{Batches of ServeRoofline-Bench.} Each batch was scored by methods not trained on it, and only then entered training; Table~\ref{tab:timeline} lists what each batch scored. Absent from training names the GPUs and models of each batch that no InferenceX training run contains. Batches 1 and 2 and the reference runs form the train split; batches 3 to 5 form the test split, which no released method trains on. Reference runs are never scored. Batches 1 to 4 and the reference runs are served with vLLM, and batch 5 with SGLang and, as its control, vLLM. Measured runs are those scored, trained on and calibrated from. All runs adds the repeats, used only to measure noise, and one warm-up run per server, as in Table~\ref{tab:datasets}.}\label{tab:batches}
\begin{center}
\small
\begin{tabular}{p{1.3cm}p{2.5cm}p{3.2cm}p{3.4cm}rrl}
\toprule
\textbf{Batch} & \textbf{GPUs} & \textbf{Models} & \textbf{Absent from training} & \textbf{Measured} & \textbf{All runs} & \textbf{Split} \\
\midrule
1 & A100, RTX A6000, RTX PRO 6000 & Llama 3.3 70B, Gemma 4 26B, Qwen3.5-9B & All GPUs; Gemma 4, Qwen3.5-9B & 272 & 367 & Train \\
2 & H100 SXM, L40S & Qwen3 4B to 32B, Llama 3.1 8B, and the models of batch 1 & L40S; all models but Llama 3.3 70B & 258 & 301 & Train \\
3 & RTX 4090, L4, RTX 5090 & Qwen3-4B, Qwen3-8B, Llama 3.1 8B & All GPUs and models, though the models are in batch 2 & 63 & 84 & Test \\
4 & H100 SXM (1, 2 and 4 GPUs), A40, RTX PRO 4500 & Qwen3-32B and Gemma 4 26B on 2 and 4 GPUs, Qwen3-32B FP8, Granite 4.2 8B, OLMo 3 7B, MiniCPM5 2B, Nemotron 3 Nano 4B & A40, RTX PRO 4500; all models, though two are in batch 2 & 84 & 104 & Test \\
4 & MI350X & Granite 4.2 8B, OLMo 3 7B, MiniCPM5 2B and Nemotron 3 Nano 4B, with default and AITER kernels & All models & 56 & 64 & Test \\
5 & H100 SXM & Qwen3-8B, Llama 3.1 8B, Qwen3-32B and Gemma 4 26B served with SGLang, three of them again with vLLM, and Gemma 4 with the radix cache on & All models & 56 & 72 & Test \\
Reference & A100, RTX PRO 6000 & Qwen3 4B to 32B, Llama 3.1 8B, Qwen3.6-35B-A3B & Never scored & 77 & 95 & Train \\
\midrule
Total & 11 distinct GPUs & 13 distinct models, 14 checkpoints & & 866 & 1,087 & \\
\bottomrule
\end{tabular}
\end{center}
\end{table}

\FloatBarrier
\section{Method}\label{sec:method}
We predict the median TPOT of a run from public specifications of its GPU and model, and from its serving settings. TPOT measures how fast a running request receives its tokens and accounts for most of its end-to-end latency.\footnote{First-token time depends mostly on queueing and scheduling, which a roofline does not model. Appendix~\ref{app:ttft} reports a first estimate of it and of end-to-end latency.} A new GPU needs its peak speed, memory bandwidth, memory size and link speed, and a new model needs a public configuration of an attention design we model. Section~\ref{sec:evaluation} sets out the protocol, and Section~\ref{sec:roofline} the roofline model on which five of our six methods build. Section~\ref{sec:methods} describes the six methods, the baselines and the one-run setting, compared in nested cross-validation at six hold-out levels. Section~\ref{sec:blind} describes the blind tests on each batch of our measurements, and the refitting of each method with batches 1 and 2 of ServeRoofline-Bench, tested on batches 3 to 5.

\subsection{Task and protocol}\label{sec:evaluation}
The task is to predict the median TPOT of a run on a GPU, a model, or both, that a method has not seen in training. Every method is scored only on runs it was not trained on, which two parts of the protocol ensure. In cross-validation, each outer fold holds out every run of a GPU, GPU family, model or attention design, and each method's settings are chosen in inner folds on the remaining runs. In the blind tests, no method is trained or tuned on its test batch. Baselines that are fitted train on the same runs as our methods, and never on the runs that score them.

\paragraph{Hold-out levels.} We define six hold-out levels (Table~\ref{tab:levels}). GPU families and
attention-design groups are our own choices. Llama 3.3 70B shares grouped-query attention with MiniMax-M2.5, but forms its own group because its feed-forward layers are dense. Each level holds out more of what a new deployment changes, from one GPU whose relatives stay in training, through a whole GPU family and the newer generation of both vendors, to a model, an attention design, and a family and a design together. We call this last level, which holds out the most, the hardest level. The newer-generation level is a single split by construction. We report it because it matches the question a buyer of new hardware faces, and the family level asks the same question over four folds.

\begin{table}[htb]
\caption{\textbf{Hold-out levels.} What each level holds out, what it trains on, and its number of folds.}\label{tab:levels}
\begin{center}
\begin{tabular}{lllr}
\toprule
\textbf{Level} & \textbf{Held out} & \textbf{Trained on} & \textbf{Folds} \\
\midrule
Near GPU & One GPU & All other GPUs & 7 \\
GPU family & Hopper, Blackwell, MI300 series or MI355X & All other families & 4 \\
Newer generation & B200, B300 and MI355X & H100, H200, MI300X, MI325X & 1 \\
Model & One model & All other models & 10 \\
Attention design & One attention design & All other designs & 8 \\
Both & One family with one design & Runs with neither & 32 \\
\bottomrule
\end{tabular}
\end{center}
\end{table}

\paragraph{Selection and scoring.} Within each outer fold, inner folds on the training runs
choose the calibrated roofline's variant and the boosting settings by median error. Outer
folds are used only for scoring. We report median absolute percentage error, its 90th and 99th percentiles, and the worst fold. We also give the mean absolute percentage error, which NeuSight reports \citep{lee2025neusight}, in Table~\ref{tab:mean} in Appendix~\ref{app:tables}. Intervals come from resampling whole concurrency curves, or whole deployments in the blind tests. We call one method significantly more accurate than another only when the 95\% interval of the difference in their median errors excludes zero. We call two methods comparable when that interval includes zero and lies within $\pm$5 points, as in an equivalence test \citep{lakens2017equivalence}. We set this margin by convention, just above measurement noise. A setting's repeats and its main run differ in TPOT by at most 4.4\%, which moves the percentage error of a close prediction by about as many points. Otherwise, we report no significant difference. Each batch's hypotheses use this rule, fixed before the batch.

\subsection{Roofline model}\label{sec:roofline}
The roofline time of a step depends on the bytes each GPU reads and the FLOPs it computes. Both depend on how the model is split across GPUs and on what its attention layers cache, which we describe first. We then define the roofline TPOT and the calibrated roofline built on it.

\paragraph{Layers and parallelism.} Each layer of a transformer holds an attention block and a feed-forward block. Tensor parallelism splits the weight matrices of every layer across GPUs, so each GPU reads a share of the weights, at the cost of collective communication in each layer \citep{shoeybi2019megatron}. In a mixture-of-experts layer \citep{shazeer2017moe}, many feed-forward experts take the place of the feed-forward block, and a gating network selects a few of them for each token. A decode step then reads only the experts that tokens in the batch select, so the bytes it reads grow with batch size up to the whole model. Expert parallelism places whole experts on different GPUs, instead of splitting each expert.

\paragraph{Attention designs.} Designs differ in what they cache and read per token. Grouped-query
attention shares keys and values between heads, and its cache splits across GPUs. Latent attention
caches one compressed vector per token, which tensor parallelism duplicates. Sliding-window,
sparse, linear and compressed attention, and the Mamba-2 layers of hybrid models, limit what each step reads, or hold a fixed-size state,
so they change how memory grows with context.

\paragraph{Roofline TPOT.} For each run, a roofline gives the time of a decode step and of a prefill per GPU at peak speed, as the
larger of compute time and memory time, plus communication. Communication is the time of the all-reduces of tensor parallelism at the GPUs' link bandwidth. This is a best case that leaves out the fixed latency of each all-reduce, a few microseconds per call even for the small messages of a decode step \citep{shen2026everyus}, so the bound is looser on more GPUs. Peak speed and bandwidth are the datasheet values, not measured ones as in \citet{williams2009roofline}, so the target GPU needs no measurement. The bound covers each step as a whole rather than each kernel, which makes it looser than a sum of per-kernel bounds. FLOP counts follow \citet{kaplan2020scaling} and \citet{hoffmann2022chinchilla}. We model each attention design
from its public configuration and engine sources. Each matrix product with the weights runs at the dense peak that the GPU publishes for the precision of those weights, or for the next wider precision it supports, and matrix products between activations run at the BF16 peak. The weights held on each GPU are those the engine loads, and a prefill computes the output head for one position per request. We take request lengths as 0.9 of the nominal length, which is the mean of the lengths the benchmark draws. The cases these rules cover and the memory inputs are given in Appendix~\ref{app:peaks}.

\paragraph{Calibrated roofline.} The calibrated roofline predicts
\begin{equation}\label{eq:roofline}
\mathrm{TPOT} = \max\!\left(\frac{t_c}{\eta_c}, \frac{t_m}{\eta_m}\right) + \frac{t_n}{\eta_n}
+ k\left(\max\!\left(\frac{p_c}{\eta_c}, \frac{p_m}{\eta_m}\right) + \frac{p_n}{\eta_n}\right)
+ \mathrm{overhead},
\end{equation}
where $t_c$, $t_m$ and $t_n$ are the compute, memory and communication times of a decode step,
$p_c$, $p_m$ and $p_n$ are the same times for a prefill, and $k$ is the number of other requests' prefills that land on each decode step. Since each running request is prefilled once and then decodes for its output length, $k$ is the running batch divided by output length. The running batch is the concurrency, capped by the requests that fit in the KV cache. With every efficiency at 1 and no overhead, Equation~\ref{eq:roofline} gives the roofline TPOT. Each efficiency is a logistic function, so it stays between 0
and 1. Its features are the engine and, depending on the variant chosen, the log batch and log context, the vendor, and whether expert parallelism or data-parallel attention is
used. Depending on the variant, the overhead is constant, differs by vendor, or scales with the number of layers or of mixture-of-experts layers. The fit minimises squared error in log TPOT, using SciPy \citep{virtanen2020scipy}. One shared intercept, with penalised engine deviations, lets an engine absent from training take a typical value.

\subsection{Compared methods}\label{sec:methods}
\paragraph{Our methods.} We fixed six methods before fitting. They are listed with the baselines added later, and with where each method is scored, in Table~\ref{tab:methods}. Our methods build on approaches in related work. The calibrated roofline applies efficiency factors to a roofline, as GenZ does, but fits them to measured runs as functions of the engine, load, vendor and parallel layout. The direct hybrid and the correction hybrid combine roofline estimates with learned regression, as \citet{imai2024roofline} do, here trained across GPUs and models on the roofline model of Section~\ref{sec:roofline}. Gradient boosting uses the histogram-based gradient-boosted trees of scikit-learn \citep{pedregosa2011sklearn}. Both hybrids use the gradient-boosted trees of XGBoost \citep{chen2016xgboost}, with the settings of \citet{fadelargerich2026wattgpu}, untuned. They differ from gradient boosting in their inputs, which include roofline times, not in the learner, and from each other in their target. The direct hybrid predicts TPOT itself, and the correction hybrid predicts the ratio of measured to roofline TPOT, which it multiplies back onto the roofline TPOT. We report the correction hybrid, the calibrated roofline, the direct hybrid and gradient boosting in Table~\ref{tab:results}, and the roofline TPOT and median efficiency in Table~\ref{tab:bias}.

\begin{table}[!t]
\caption{\textbf{Compared methods and where each is scored.} Every method sees public specifications of the GPU and model and the run's serving settings. Roofline times are the compute, memory and communication times of a decode step and of a prefill. CV is nested cross-validation on InferenceX, and columns 1 to 5 are the blind tests on batches 1 to 5 of our measurements. A check mark shows where each method is scored. In batch 3, the correction hybrid, calibrated roofline and both WattGPU versions are also scored after training with batches 1 and 2, and in batches 4 and 5 the correction hybrid and calibrated roofline.}\label{tab:methods}
\begin{center}
\small
\begin{tabular}{lp{0.48\linewidth}cccccc}
\toprule
\textbf{Method} & \textbf{How it predicts median TPOT} & \textbf{CV} & \textbf{1} & \textbf{2} & \textbf{3} & \textbf{4} & \textbf{5} \\
\midrule
Roofline TPOT & The fastest possible decode step, plus communication and prefill between steps, with no fitting & \cmark & \cmark & \cmark & \cmark & \cmark & \cmark \\
Median efficiency & Roofline TPOT divided by the median ratio of roofline to measured TPOT for the same engine in training & \cmark & & & & & \\
Gradient boosting & Tuned gradient boosting on log TPOT, from specifications and settings without roofline times & \cmark & & & & & \\
Direct hybrid & XGBoost on log TPOT, from specifications, settings and roofline times & \cmark & & & & & \\
Correction hybrid & The same XGBoost model on the log ratio of measured to roofline TPOT, multiplied back onto the roofline TPOT & \cmark & \cmark & \cmark & \cmark & \cmark & \cmark \\
Calibrated roofline & Roofline times divided by fitted efficiencies, plus a fitted overhead (Equation~\ref{eq:roofline}) & \cmark & \cmark & \cmark & \cmark & \cmark & \cmark \\
\midrule
WattGPU, as described & XGBoost on TPOT, from WattGPU's features with our serving settings, as its paper describes & \cmark & \cmark & \cmark & \cmark & \cmark & \cmark \\
WattGPU, released & The same features, on log TPOT with 100 trees, as in its released code & \cmark & \cmark & \cmark & \cmark & & \\
GenZ & Released package at its default efficiency, on the models it ships configurations for & \cmark & \cmark & \cmark & \cmark & & \\
GenZ, scaled & GenZ times one factor fitted on the training runs & \cmark & & \cmark & & & \\
Bandwidth scaling & TPOT measured for the same setting on another GPU, times the ratio of memory bandwidths & \cmark & \cmark & \cmark & \cmark & & \\
Constant & The calibration run's measured TPOT, for every run of that GPU and model & & & & \cmark & & \\
\bottomrule
\end{tabular}
\end{center}
\end{table}

\paragraph{Published baseline.} We add WattGPU \citep{fadelargerich2026wattgpu} as a published baseline, run from its released code\footnote{\url{https://github.com/maufadel/wattgpu}} with the hyperparameters of its paper and no tuning. Its features describe one GPU serving a dense model at FP16 under two load levels. We replaced the load level with concurrency and the prompt and output lengths, added the GPU count, precision and engine, and used our attention design as the model type. Its roofline features count FP16 weights of all parameters, as in its code. We also score, in cross-validation only, a variant that counts the active parameters at the run's precision. WattGPU's released code fits the logarithm of latency with 100 trees, where its paper describes latency with 200 trees, so we froze both versions and report them as described and as released. WattGPU is scored on the same folds and test runs as our methods.

\paragraph{Analytical and rule baselines.} We add two more baselines. GenZ \citep{bambhaniya2024genz} runs from its released package (genz-llm 0.0.16)\footnote{\url{https://github.com/abhibambhaniya/GenZ-LLM-Analyzer}} with its default efficiency, on GPU systems built from our hardware table, and covers the models it ships configurations for. To test whether its default efficiency alone explains its error, we also scale GenZ by one factor fitted on the training runs. Bandwidth scaling is the rule a practitioner would use, in the spirit of Habitat \citep{yu2021habitat}, which scales measured times from one GPU to another. It scales the TPOT measured for the same setting on another GPU by the ratio of their memory bandwidths, taking the median when several references match. When two GPUs are compared, the spec-sheet rule prefers the GPU with the higher memory bandwidth, then the higher peak speed (Section~\ref{sec:res-levels}). Each baseline is compared with our methods on exactly the runs it covers (Table~\ref{tab:methods}).

\paragraph{One measured run.} A practitioner can often run one short benchmark on a new GPU before committing to it. We therefore also test a few-shot setting, fixed before scoring. For each unseen GPU, GPU count and model, each method's predictions are rescaled by its error on one measured run, the 1k/1k run at the concurrency nearest 8. In the two-run variant, a second run, 8k/1k at the concurrency nearest 64, is added, and the error is interpolated between the two runs according to the number of cached tokens a decode step reads. The methods are not refitted, and the calibration runs are not scored. In cross-validation, one run per GPU, GPU count and model calibrates that group's runs on every engine. Runs at another GPU count calibrate less well (Appendix~\ref{app:calrun}). Since a run measures the efficiency of the engine it ran on, our released runs calibrate deployments on their own engine, vLLM for all but the SGLang runs of batch 5. This setting needs access to the target GPU, so we report it apart from the zero-shot results. ServeRoofline-Bench includes such a run for every GPU, GPU count and model it covers, so users of those GPUs can apply this calibration without measuring anything themselves.

\subsection{Blind tests}\label{sec:blind}
We test the methods blind on our own measurements, batch by batch. Each method's features, settings search and training runs were fixed before the hardware of its test batch was measured, and no method is trained or tuned on its test batch. What was fixed before each batch, and the analyses added after it was scored, are listed in Table~\ref{tab:timeline} in Appendix~\ref{app:blind}.

\paragraph{Blind test on batch 1.} The correction hybrid and calibrated roofline are fitted on all usable InferenceX runs. The specifications of each GPU and model come from public datasheets and configurations, and the scoring plan was fixed before any latency was read. None of the three GPUs appears in training. Llama 3.3 70B is a model in training, while the other two are absent from training. We count a model as new when its name is absent, as in our model level. Qwen3.5-9B shares a family name with a training model, but pairs linear attention with dense feed-forward layers, which no training model does. Repeat runs measure noise. Three runs of a setting on one server give its spread on that server. We call every run of a setup other than these repeats a main run. Comparing the three repeats with the main run of the same setting, measured on another server, gives the change that a fresh server brings. Reporting such variability follows common guidance for performance measurement \citep{hoefler2015benchmarking}. The 1k/8k runs of batch 1, measured later on the same 16 setups, are scored with the same methods.

\paragraph{Blind test on batch 2.} The H100 SXM appears in training and the L40S does not, and Llama 3.3 70B is the only model of batch 2 in training. The baselines and the calibration were fixed before any of their predictions on these runs. Before adding the baselines, we scored the main methods on eight of the 15 setups, so we also report the other seven separately (Table~\ref{tab:second}).

\paragraph{Training with ServeRoofline-Bench.}\label{sec:retrain} Once scored, batches 1 and 2 can join the training data. We ask whether adding them to InferenceX reduces error on GPUs and models that are still held out, with and without one measured run. The protocol was fixed before any refit. Each GPU of batches 1 and 2 is held out in turn, then each of the seven models absent from InferenceX, then Qwen3-4B and Qwen3-32B together, to test transfer across size within one family. When a GPU or model is held out, all its runs leave training, InferenceX runs included. For each held-out unit, the correction hybrid, the calibrated roofline and both versions of WattGPU are fitted twice from scratch with the nested selection above, on InferenceX alone and on InferenceX with the rest of our runs. Both fits are scored on the same held-out runs. The calibration run of the one-run setting is never in training and is not scored. Repeat runs stay out of training, so no setting counts twice. Our 530 runs enter unweighted beside the 3,286 InferenceX runs. In a variant fixed in advance, we duplicate each of our runs about six times in training so that the two sources have equal total weight. Differences are reported with 95\% intervals from resampling whole concurrency curves. Finally, each method is fitted on all 3,816 runs.

\paragraph{Blind test on batch 3.}\label{sec:batch3} Batch 3 tests one measured run, and the methods trained with batches 1 and 2, on GPUs that appear neither in InferenceX nor in batches 1 and 2. We fixed its hypotheses before the first run. Of the seven main runs of each GPU and model, the 1k/1k run at concurrency 8 calibrates the pair, the 8k/1k run at concurrency 64 adds the second run of the two-run setting, and the other five, the check runs, are scored. We test five hypotheses, H1 to H5, pooled over GPUs and models. Hypothesis numbers follow the protocols fixed before each batch, none of which uses H6. H1 holds if the roofline TPOT rescaled by one run has a median error below 10\%. H2 and H3 hold if this rescaled roofline TPOT is more accurate than a constant baseline, which predicts the calibration run's measured TPOT for every run, and than every zero-shot method. H4 and H5 hold if a run borrowed from the most similar measured GPU, or from the most similar model on the target GPU, is more accurate than no run. Each hypothesis is reported as holding or not, with a 95\% bootstrap interval on the difference in median error that resamples GPU and model groups. The most similar GPU is the L40S of batch 2 for the RTX 4090 and L4, and the RTX PRO 6000 for the RTX 5090, from the reference runs of the same models. The most similar model shares family, attention design and precision, and is nearest in size. Methods trained on InferenceX alone and with batches 1 and 2 are scored side by side.

\paragraph{Blind test on batch 4.}\label{sec:batch4} Batch 4 asks whether the findings of batch 3 hold for model families absent from all training data, and how the share of the bound changes with the number of GPUs. We fixed three hypotheses before the first run, and score the methods trained for batch 3. H7 holds if, for Qwen3-32B and Gemma 4 on the H100 SXM, the median share of the bound falls from one to two to four GPUs, and the correction hybrid trained on InferenceX is more accurate on four GPUs than on one. The one-GPU runs are those of batch 2. H8 holds if, on four model families absent from InferenceX and from batches 1 and 2 (Granite 4.2 8B, OLMo 3 7B, MiniCPM5 2B and Nemotron 3 Nano 4B), the correction hybrid trained with batches 1 and 2 is more accurate than the one trained on InferenceX alone, with a 95\% interval resampling GPU and model groups. H1, repeated from batch 3, holds if the roofline TPOT rescaled by one run has a median error below 10\% on the same runs. The first three families run on A40 and RTX PRO 4500 GPUs, which are absent from all training data. Nemotron 3 Nano 4B, which mixes Mamba-2 \citep{dao2024mamba2} layers with attention, runs on one H100 SXM. Qwen3-32B in FP8, beside its BF16 runs of batch 2, is reported without a hypothesis. Calibration and check runs follow batch 3. The four new families also run on one AMD MI350X, a GPU absent from all training data. H8c and H1c repeat H8 and H1 on these runs and are scored apart from the NVIDIA runs. We fixed these hypotheses, the MI350X specification and a ROCm runner with the serving settings of batch 4 before the first MI350X run, after the NVIDIA runs had been scored. The NVIDIA scores are unchanged when rescored with the MI350X specification and runner.

\paragraph{Engine-controlled blind test on batch 5.}\label{sec:batch5} Every earlier batch is served with vLLM. Batch 5 is an engine-controlled test. It keeps the GPU, models and serving settings of batch 2 and changes only the engine, and its vLLM runs on the same server are the control. The two engines run in turn on that server, so the hardware is the same for both. Batch 5 asks whether one measured run still calibrates the methods when another serving engine runs the model, and whether a run on one engine calibrates another. We served four models of batch 2 on one H100 SXM with SGLang \citep{zheng2024sglang}, and three of them, Qwen3-8B, Llama 3.1 8B and Gemma 4 26B, again with vLLM on the same server. SGLang's memory fraction of 0.85 was chosen to give about the same KV cache as vLLM at 0.9, as the dense models confirm, and the methods read each engine's runs with that engine's memory rule (Appendix~\ref{app:peaks}). For Gemma 4, SGLang splits its cache between sliding-window and full-attention layers, and its full-attention layers hold fewer tokens than under vLLM. The methods therefore assume more running requests than SGLang runs. We fixed two hypotheses before the first run, and score the methods trained for batch 3. H9 repeats H1 on SGLang and holds if the roofline TPOT rescaled by one SGLang run has a median error below 10\%. H10 holds if the roofline TPOT rescaled instead by the vLLM run of the same model on the same server has a median error below 10\%. Calibration and check runs follow batch 3. Qwen3-32B is served with SGLang only; its vLLM run comes from batch 2 on another H100 SXM and is reported without a hypothesis. The vLLM runs of batch 5 repeat runs of batch 2, so the methods trained with batches 1 and 2 are not scored on them.

\paragraph{External test.} We also scored the methods once on the subset of Watt Counts \citep{fadelargerich2026wattcounts} used by \citet{fadelargerich2026wattgpu}, measured one request at a time on one GPU, as a test on another group's measurements.
\section{Results}
In this section, we first report error at each hold-out level in cross-validation, and on the model of batch 1 that is in training (Section~\ref{sec:res-levels}). We then report where corrections trained on InferenceX overestimate latency on our runs, and how this error varies with the share of the bound and the number of GPUs (Section~\ref{sec:res-share}). Two ways of reducing this error follow, namely one measured run on the target GPU (Section~\ref{sec:res-onerun}) and training with ServeRoofline-Bench (Section~\ref{sec:res-training}). We close with the tests on an AMD GPU, on another serving engine and on the external Watt Counts subset (Section~\ref{sec:res-other}). We bring the main results together in Table~\ref{tab:main}, in cross-validation and in every blind test. The table covers the correction hybrid trained on InferenceX alone and with batches 1 and 2 of ServeRoofline-Bench, and the roofline TPOT alone and rescaled by one measured run. The detailed table of each blind test is in Appendix~\ref{app:blind}.

\begin{table}[!t]
\caption{\textbf{Main results.} Median TPOT error in percent in cross-validation on InferenceX and on every blind test. The correction hybrid is trained on InferenceX alone (IX) or with batches 1 and 2 of ServeRoofline-Bench (IX+B); overestimated is the fraction of runs the IX hybrid predicts above the measured value. GPUs per model is the number of GPUs each model is split across in the scored runs. The roofline TPOT has no fitted parameters. It is shown alone and rescaled by one measured run on the target GPU, and the rescaled version is scored on every run except the calibration runs. Dashes mark scores the protocol does not give. IX+B is trained on batches 1 and 2, so it is not scored on them. One-run calibration was fixed during batch 2, so batch 1 has no blind score with it, and cross-validation applies it to the fitted methods only (Table~\ref{tab:fewshot}). Batch 5, an engine-controlled test, repeats batch 2's setups with SGLang beside vLLM. Its vLLM runs repeat runs in IX+B's training data, so IX+B is not scored on them. On SGLang, Qwen3-8B and Llama 3.1 8B run within 8\% of their vLLM TPOT, close to IX+B's training runs, and on Qwen3-32B and Gemma 4, IX+B's median error is 5\% (Section~\ref{sec:res-other}). In cross-validation, IX+B comes from refitting with batches 1 and 2 and scoring on held-out InferenceX runs (Appendix~\ref{app:ixcheck}). Each blind test's detailed table, with every method, 90th percentiles and the baselines, is in Appendix~\ref{app:blind}.}\label{tab:main}
\begin{center}
\small
\resizebox{\linewidth}{!}{%
\begin{tabular}{llcrrrrrr}
\toprule
& \textbf{Absent from} & \textbf{GPUs per} & & \multicolumn{3}{c}{\textbf{Correction hybrid}} & \multicolumn{2}{c}{\textbf{Roofline TPOT}} \\
\cmidrule(lr){5-7}\cmidrule(lr){8-9}
\textbf{Test} & \textbf{InferenceX training} & \textbf{model} & \textbf{Runs} & \textbf{IX} & \textbf{Overestimated} & \textbf{IX+B} & \textbf{Alone} & \textbf{One run} \\
\midrule
Cross-validation, one GPU held out & The GPU & 1 to 8 & 3,286 & 11.7 & 59\% & 11.3 & 68.5 & -- \\
Cross-validation, GPU family and design held out & GPU family, attention design & 1 to 8 & 3,286 & 27.5 & 64\% & 23.5 & 68.5 & -- \\
\midrule
Batch 1 & All GPUs; 2 of 3 models & 1 to 4 & 224 & 41.8 & 87\% & -- & 37.0 & -- \\
Batch 2 & L40S; 7 of 8 models & 1, 2 & 258 & 40.8 & 95\% & -- & 25.6 & 4.1 \\
Batch 3 & All GPUs and models & 1 & 45 & 63.0 & 96\% & 11.5 & 17.6 & 5.5 \\
Batch 4, new model families & A40, RTX PRO 4500; all models & 1 & 35 & 55.5 & 100\% & 10.4 & 25.3 & 3.8 \\
Batch 4, two and four H100 SXM & Both models & 2, 4 & 20 & 20.6 & 70\% & 14.7 & 40.8 & 6.2 \\
Batch 4, MI350X, default kernels & The GPU and all models & 1 & 20 & 23.9 & 55\% & 24.4 & 75.4 & 23.3 \\
Batch 4, MI350X, AITER kernels & The GPU and all models & 1 & 20 & 44.7 & 100\% & 22.4 & 55.9 & 21.7 \\
Batch 5, SGLang & All models & 1 & 20 & 46.3 & 100\% & 3.1 & 29.3 & 4.2 \\
Batch 5, vLLM & All models & 1 & 15 & 47.5 & 93\% & -- & 27.1 & 6.7 \\
\bottomrule
\end{tabular}}
\end{center}
\end{table}

\subsection{Error by hold-out level}\label{sec:res-levels}
We report cross-validated accuracy at the six hold-out levels, the baselines, the settings where prediction works well, and how well each method names the faster of two GPUs. We close with the blind test of batch 1 on a model in training.

\begin{figure}[!htbp]
\begin{center}
\includegraphics[width=\linewidth]{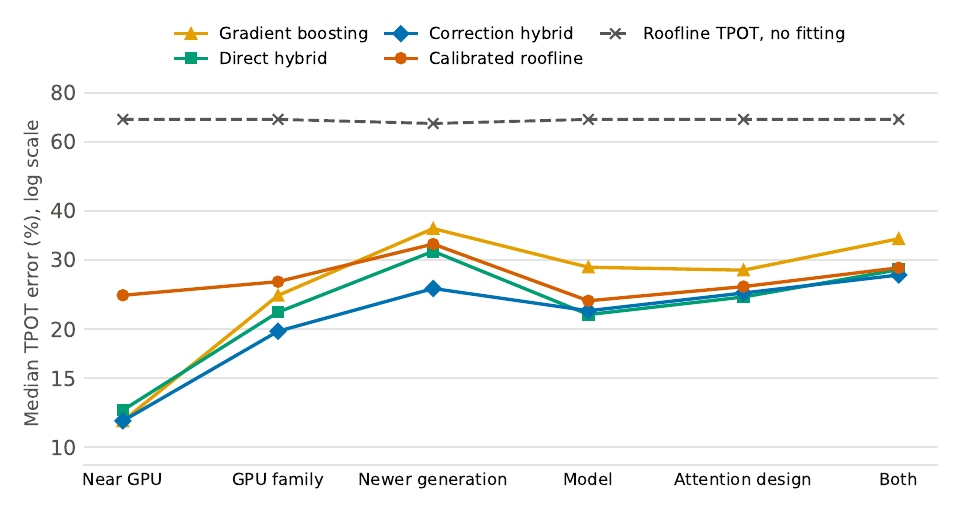}
\end{center}
\caption{\textbf{Error grows fastest for gradient boosting and slowest for the calibrated roofline.} Median TPOT error by hold-out level in cross-validation, for the three learned methods, the calibrated roofline and the roofline TPOT, on a log scale; the roofline TPOT stays at 66.8 to 68.5\% at every level. Lower is better.}\label{fig:levels}
\end{figure}

\paragraph{Accuracy by level.} Error grows from the near-GPU level to the hardest, fastest for gradient boosting, which learns TPOT without the roofline, and slowest for the calibrated roofline (Table~\ref{tab:results} and Figure~\ref{fig:levels}). From the near-GPU level to the hardest, the median error of gradient boosting grows by 22 points, that of each hybrid by 16, and that of the calibrated roofline by 4, while that of the roofline TPOT is unchanged. When each model is weighted equally, error also grows from the near-GPU level to the hardest. The roofline TPOT and median efficiency are less accurate than our four fitted methods (Table~\ref{tab:bias}, which also gives the direction of error). The exception is the newer-generation level, where gradient boosting's median error is 6.2 points lower than median efficiency's, with no significant difference (95\% interval 11.3 points lower to 0.5 points higher). The calibrated roofline has a median error of 24 to 29\% at five of the six levels, and 33\% when the newer generation is held out. The correction hybrid's 99th percentile is lower than the calibrated roofline's at the near-GPU, newer-generation and hardest levels. At the other three it shows no significant difference, though it is 18 and 14 points lower at the model and architecture levels. WattGPU as described is less accurate than the correction hybrid at every level, and than the calibrated roofline at every level except the near-GPU level, where the two are comparable. Its variant that counts active parameters at the run's precision is less accurate than WattGPU with its own features at four of the six levels.

\begin{table}[!t]
\caption{\textbf{Error by hold-out level.} Median TPOT error, with 90th and 99th percentiles in parentheses, by hold-out level. WattGPU is the published baseline, as its paper describes it and as its released code runs it. The Per model column averages the correction hybrid's median error on each model, so each model counts once. Bold marks the lowest median at each level. All values are percentages.}\label{tab:results}
\begin{center}
\resizebox{\linewidth}{!}{%
\begin{tabular}{lrrrrrrrr}
\toprule
& & \multicolumn{7}{c}{\textbf{Median TPOT error (90th, 99th percentile)}} \\
\cmidrule(lr){3-9}
\textbf{Level} & \textbf{Runs} & \textbf{Correction hybrid} & \textbf{Per model} & \textbf{Calibrated roofline} & \textbf{Direct hybrid} & \textbf{Boosting} & \textbf{WattGPU, as described} & \textbf{WattGPU, released} \\
\midrule
Near GPU & 3,286 & \textbf{11.7} (43, 88) & 12.8 & 24.4 (63, 127) & 12.4 (45, 103) & \textbf{11.7} (37, 121) & 24.2 (60, 146) & 19.0 (46, 93) \\
GPU family & 3,286 & \textbf{19.7} (56, 132) & 22.5 & 26.4 (71, 127) & 22.1 (59, 119) & 24.4 (59, 142) & 33.4 (81, 222) & 31.1 (68, 164) \\
Newer generation & 2,188 & \textbf{25.4} (96, 163) & 35.4 & 32.9 (76, 316) & 31.6 (100, 193) & 36.1 (143, 320) & 90.7 (243, 401) & 89.9 (207, 324) \\
Model & 3,286 & 22.3 (62, 115) & 21.6 & 23.6 (60, 133) & \textbf{21.8} (67, 132) & 28.8 (92, 163) & 31.5 (117, 224) & 28.4 (73, 171) \\
Attention design & 3,286 & 24.7 (64, 120) & 26.8 & 25.7 (68, 135) & \textbf{24.1} (67, 132) & 28.3 (93, 173) & 32.8 (118, 224) & 31.2 (76, 171) \\
Both & 3,286 & \textbf{27.5} (78, 132) & 28.7 & 28.7 (73, 214) & 28.3 (89, 182) & 34.0 (115, 255) & 39.4 (153, 314) & 39.4 (100, 251) \\
\bottomrule
\end{tabular}}
\end{center}
\end{table}

\paragraph{Baselines.} The released version of WattGPU is more accurate than the version its paper describes at the near-GPU, GPU-family and model levels (Table~\ref{tab:results}). The two are comparable at the attention-design and hardest levels, with no significant difference at the newer-generation level. The other baselines fixed during batch 2 are scored on the runs they cover (Table~\ref{tab:baselines}). Bandwidth scaling needs the same setting measured on another GPU, so it covers no run at the levels with an unseen model. Bandwidth scaling is less accurate than the correction hybrid at the near-GPU and GPU-family levels, with no significant difference at the newer-generation level. GenZ at its default efficiency is less accurate than the correction hybrid and the calibrated roofline at every level. Scaled by one factor fitted on the training runs, GenZ remains less accurate than the correction hybrid at the three GPU levels, and than the calibrated roofline at the near-GPU and GPU-family levels.

\begin{table}[!t]
\caption{\textbf{Baselines on the runs they cover.} Median TPOT error in percent in cross-validation. Bandwidth scaling is scored on the runs with a reference of the same setting on another training GPU, and GenZ on the Llama 3.3 70B runs it covers. Each is compared with the correction hybrid and the calibrated roofline on the same runs. Scaled GenZ needs training runs of the same model, which the levels with an unseen model do not have.}\label{tab:baselines}
\begin{center}
\resizebox{\linewidth}{!}{%
\begin{tabular}{lrrrrrrrrr}
\toprule
& \multicolumn{4}{c}{\textbf{Bandwidth scaling}} & \multicolumn{5}{c}{\textbf{GenZ}} \\
\cmidrule(lr){2-5}\cmidrule(lr){6-10}
\textbf{Level} & \textbf{Runs} & \textbf{Rule} & \textbf{Correction hybrid} & \textbf{Calibrated roofline} & \textbf{Runs} & \textbf{Default} & \textbf{Scaled} & \textbf{Correction hybrid} & \textbf{Calibrated roofline} \\
\midrule
Near GPU & 2,473 & 21.4 & 10.7 & 24.3 & 678 & 58.8 & 25.3 & 9.3 & 17.4 \\
GPU family & 2,277 & 27.3 & 19.3 & 27.2 & 678 & 58.8 & 26.0 & 10.4 & 17.9 \\
Newer generation & 680 & 20.6 & 19.6 & 29.3 & 383 & 63.3 & 25.3 & 9.3 & 23.8 \\
Model & 0 & -- & -- & -- & 678 & 58.8 & -- & 37.5 & 26.9 \\
Attention design & 0 & -- & -- & -- & 678 & 58.8 & -- & 37.5 & 39.4 \\
Both & 0 & -- & -- & -- & 678 & 58.8 & -- & 39.5 & 43.3 \\
\bottomrule
\end{tabular}}
\end{center}
\end{table}

\begin{table}[!t]
\caption{\textbf{Other baselines and direction of error.} By level. Roofline TPOT and Median efficiency, which scales it by a per-engine factor, are given as median error. Bias is the median ratio of predicted to measured TPOT, minus one, so a positive value means an overestimate. Calibrated minus hybrid is the calibrated roofline's median error minus the correction hybrid's, in points, with a 95\% interval resampling whole concurrency curves, so a positive value favours the hybrid.}\label{tab:bias}
\begin{center}
\small
\begin{tabular}{lrrrrr}
\toprule
\textbf{Level} & \textbf{Hybrid bias} & \textbf{Calibrated bias} & \textbf{Calibrated minus hybrid} & \textbf{Roofline TPOT} & \textbf{Median efficiency} \\
\midrule
Near GPU & +3.6 & +15.1 & +12.7 (+10.6 to +15.6) & 68.5 & 38.9 \\
GPU family & +11.8 & +16.3 & +6.7 (+4.1 to +9.4) & 68.5 & 39.9 \\
Newer generation & +22.5 & +28.4 & +7.6 (+2.8 to +11.2) & 66.8 & 42.3 \\
Model & +8.8 & +2.9 & +1.3 (-1.6 to +4.0) & 68.5 & 39.1 \\
Attention design & +8.5 & +12.0 & +0.9 (-1.6 to +3.4) & 68.5 & 39.2 \\
Both & +14.3 & +7.3 & +1.2 (-2.0 to +4.4) & 68.5 & 40.0 \\
\bottomrule
\end{tabular}
\end{center}
\end{table}

\paragraph{Where prediction works well.} At the near-GPU level, prediction works best where training holds similar runs, for example on the B200, whose close relative, the B300, is in training (Table~\ref{tab:groups} in Appendix~\ref{app:tables}). Error is highest on the MI355X GPU, the ATOM engine, and the gpt-oss-120b and GLM-5.1 models.

\paragraph{Learned methods against the calibrated roofline.} At the near-GPU level, all three learned methods are about twice as accurate as the calibrated roofline. At the GPU-family level the two hybrids stay ahead, and at the newer-generation level only the correction hybrid does. The correction hybrid is significantly more accurate than the calibrated roofline at all three GPU levels. At the levels with an unseen model or design, the correction hybrid is comparable to the calibrated roofline (Table~\ref{tab:bias}), and so is the direct hybrid. Gradient boosting is less accurate than the calibrated roofline at the model level and when a GPU family and an attention design are both held out, with no significant difference at the attention-design level.

\begin{figure}[!htbp]
\begin{center}
\includegraphics[width=0.94\linewidth]{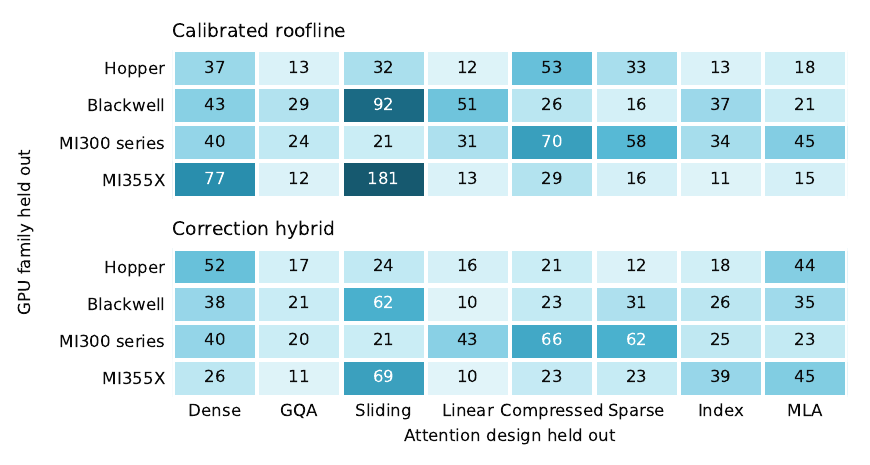}
\end{center}
\caption{\textbf{GPU family and attention design held out.} Median TPOT error (\%) for each pair. Darker cells mean larger error, and colour saturates at 100\%.}\label{fig:both}
\end{figure}

\paragraph{Worst cases.} Pooled medians hide large differences between folds (Figure~\ref{fig:both}). When a GPU family and an attention design are both held out, error concentrates in a few pairs, and the worst fold differs by method.

\paragraph{Sensitivity to the training data.} We refit the methods after each of 19 changes to the training data, which remove one model, one precision or a random 10\% of concurrency curves, with the calibrated roofline's settings held at those chosen on all runs. The correction hybrid has the lower median error on held-out GPUs in all 19 refits, and the calibrated roofline on held-out models in 14. 

\paragraph{Comparing GPUs.} To choose between two GPUs, a practitioner only needs to name the faster one. We score pairs of runs that differ only in GPU and have a measured TPOT gap above 20\%. Pairs within a vendor (both GPUs from NVIDIA or both from AMD) are scored separately from pairs across vendors (Table~\ref{tab:comparison}). Across vendors, the correction hybrid names the faster GPU more often than the spec-sheet rule, which does no better than chance. It also names the faster GPU more often than the calibrated roofline at every level except the newer generation, where both name it in every pair. Within a vendor, the rule is comparable to the hybrid or names the faster GPU more often. The exception is the newer-generation level, where the rule names the faster GPU in none of the 14 pairs. Across vendors, the hybrid names the faster GPU significantly more often than the spec-sheet rule at every level, with an interval that allows for dependent pairs (Table~\ref{tab:lead} in Appendix~\ref{app:tables}). At the newer-generation level, however, every cross-vendor pair is a Blackwell GPU against the MI355X. On batches 1 to 3, all from one vendor, every method and the spec-sheet rule name the faster deployment in at least nine in ten pairs whose measured TPOT differs by more than 20\%, including choices of GPU count. None of them reliably names the faster of two deployments closer than that (Table~\ref{tab:decisions} in Appendix~\ref{app:tables}).

\begin{table}[!htbp]
\caption{\textbf{Naming the faster GPU.} Share of GPU pairs with a measured gap above 20\% where the faster GPU is named correctly, in percent, for pairs from one vendor and from two. Higher is better, and bold marks the best in each group. Calibrated is the calibrated roofline. The spec-sheet rule prefers higher memory bandwidth, then higher peak speed, and pairs it cannot separate count as wrong. On the newer generation, every same-vendor pair is B200 against B300, which the rule cannot separate.}\label{tab:comparison}
\begin{center}
\small
\begin{tabular}{lrrrrrrrr}
\toprule
& \multicolumn{4}{c}{\textbf{Same vendor}} & \multicolumn{4}{c}{\textbf{Cross vendor}} \\
\textbf{Level} & \textbf{Pairs} & \textbf{Hybrid} & \textbf{Calibrated} & \textbf{Rule} & \textbf{Pairs} & \textbf{Hybrid} & \textbf{Calibrated} & \textbf{Rule} \\
\midrule
Near GPU & 801 & 93 & 70 & \textbf{95} & 1,266 & \textbf{96} & 86 & 49 \\
GPU family & 801 & 81 & 66 & \textbf{95} & 1,266 & \textbf{77} & 70 & 49 \\
Newer generation & 14 & \textbf{93} & \textbf{93} & 0 & 315 & \textbf{100} & \textbf{100} & 0 \\
Model & 801 & 96 & \textbf{97} & 95 & 1,266 & \textbf{94} & 83 & 49 \\
Attention design & 801 & 96 & \textbf{97} & 95 & 1,266 & \textbf{93} & 83 & 49 \\
Both & 801 & 85 & 78 & \textbf{95} & 1,266 & \textbf{80} & 57 & 49 \\
\bottomrule
\end{tabular}
\end{center}
\end{table}

\paragraph{A model in training on new GPUs.} Batch 1 runs Llama 3.3 70B, a model in training, on the A100 and RTX A6000 in three deployments. On these three deployments, the correction hybrid has a median error of 8.4\% and the calibrated roofline 20.2\% (Table~\ref{tab:independent} in Appendix~\ref{app:blind}).

\subsection{Overestimates on new deployments and the share of the bound}\label{sec:res-share}
We report where corrections trained on InferenceX overestimate latency in the blind tests, and how this error varies with the share of the bound and with the number of GPUs. We then report the baselines on these runs, and the runs that are faster than the bound.

\paragraph{Blind tests.} In batch 1, on the two models absent from training, the correction hybrid overestimates latency on most runs. Its median error exceeds its error at the hardest cross-validated level. On the RTX PRO 6000, the correction hybrid overestimates latency on every run of all three models. All three models reach a larger share of the bound on this GPU than on the A100 and RTX A6000. Model size may also be related to the share of the bound. In batch 1, the two new models are smaller than any training model and reach a larger share of the bound than any held-out training model. Qwen3.5-9B also pairs linear attention with dense feed-forward layers, a combination absent from training, so in batch 1 the two effects cannot be separated.

Our fitted methods overestimate latency on almost every run of batch 2, both on the H100 SXM, which appears in training, and on the L40S, which does not (Table~\ref{tab:second} in Appendix~\ref{app:blind}). As on the RTX PRO 6000 in batch 1, these GPUs run the models close to their roofline TPOT, at a median share of the bound of 73\% and 76\%. Unlike in cross-validation, the roofline TPOT is the most accurate method without a measured run.

Trained on InferenceX alone, the correction hybrid and the calibrated roofline overestimate latency on almost every one of the 45 check runs of batch 3, on GPUs absent from all training data, while the roofline TPOT never does (Table~\ref{tab:third} in Appendix~\ref{app:blind}). The hybrid's error is also larger than on batch 2.

On the four new model families of batch 4, the correction hybrid trained on InferenceX overestimates latency on every run (Table~\ref{tab:fourth} in Appendix~\ref{app:blind}, with every method's error on the check runs of the new families and of two and four GPUs).

\paragraph{Measurement noise.} Across the 20 repeated settings of batches 1 and 2, three runs on one server differ by a median of 0.4\% and at most 4.1\%, and a fresh server changes TPOT by a median of 0.2\% and at most 3.3\%. Taking a setting's three repeats and its main run together, the largest spread is 4.4\%. Noise is therefore far smaller than these errors, and running every concurrency of a setup on one server does not bias the results. In batch 3, three repeats of one setting on each GPU differ by at most 0.1\%.

\paragraph{Share of the bound.} Few InferenceX runs come close to the bound, while more than half of ours exceed 70\% of it. Batch 3 runs come closest, at a median share of the bound of 82\%, and the correction hybrid trained on InferenceX has its largest error of the first three batches there. The correction, learned from runs far from the bound, overestimates latency on runs near it, even for a known model or a GPU in training. Its predictions place our runs at a median of 49\% of the bound, where the measured runs reach 71\%, so it overestimates latency on 91\% of them. The gap comes from what the correction has seen, not from how it is defined, since adding runs this close to the bound to training lowers its error in every blind test on NVIDIA GPUs where it is scored (Section~\ref{sec:res-training}). How close a run comes to the bound depends on the deployment more than on the GPU. On the H100 SXM, InferenceX runs reach a median share of the bound of 39\% and our runs 73\%. On the A100 and RTX A6000, Llama 3.3 70B reaches a share of the bound slightly above its share on the H100 and H200 in InferenceX at the same GPU count, although the GPUs differ.

\paragraph{Number of GPUs.} Across InferenceX, the median share of the bound falls as a model is split across more GPUs, from 53\% on one GPU to 22\% on eight (Table~\ref{tab:share}). Part of this fall may come from the bound itself, which leaves out the fixed latency of each all-reduce (Section~\ref{sec:roofline}). Most InferenceX runs use four or eight GPUs, and only 10\% use one, while most of ours use one or two. On the main runs of batches 1 to 4 on NVIDIA GPUs, the correction hybrid trained on InferenceX overestimates TPOT by a median of 51\% on one GPU, 26\% on two and 12\% on four, and by 47\%, 20\% and 18\% on the H100 SXM, which is in training. The number of GPUs varies together with model size and serving settings, so these figures mix their effects. Batch 4 holds the model fixed and varies only the number of GPUs.

Batch 4 tests the relation between the share of the bound and the number of GPUs with H7, which does not hold. On the H100 SXM, the share of the bound falls as GPUs are added, for both models (Table~\ref{tab:gpucount}). On Gemma 4, the correction hybrid trained on InferenceX is more accurate on two and four GPUs than on one. On Qwen3-32B it is not, with an error of 25\% on one GPU, 21\% on two and 29\% on four. In FP8, Qwen3-32B reaches 70\% of the bound on one H100 SXM, against 79\% in BF16, and the correction hybrid's error is 14\% against 25\%.

\begin{table}[!htbp]
\caption{\textbf{How close runs come to the roofline TPOT.} The share of the bound is the roofline TPOT over the measured TPOT, so 100\% would be a run at the bound. Rows give InferenceX runs by the number of GPUs a model is split across, and our main runs by batch, without the later 1k/8k runs of batch 1. The correction hybrid and calibrated roofline learn from InferenceX runs, almost none of which come as close to the bound as ours.}\label{tab:share}
\begin{center}
\small
\begin{tabular}{llrrr}
\toprule
\textbf{Runs} & \textbf{Group} & \textbf{Count} & \textbf{Median share} & \textbf{Share above 70\%} \\
\midrule
InferenceX & 1 GPU & 317 & 53\% & 13\% \\
 & 2 GPUs & 544 & 41\% & 2\% \\
 & 4 GPUs & 1,099 & 33\% & 1\% \\
 & 8 GPUs & 1,326 & 22\% & 0\% \\
 & All & 3,286 & 32\% & 2\% \\
\midrule
Ours & Batch 1 & 224 & 63\% & 37\% \\
 & Batch 2 & 258 & 74\% & 72\% \\
 & Batch 3 & 63 & 82\% & 89\% \\
 & All & 545 & 73\% & 59\% \\
\bottomrule
\end{tabular}
\end{center}
\end{table}

\begin{table}[!htbp]
\caption{\textbf{More GPUs, further from the bound.} Median share of the bound and median TPOT error of the correction hybrid trained on InferenceX, over the seven main runs of each model on H100 SXM. The one-GPU runs are those of batch 2.}\label{tab:gpucount}
\begin{center}
\small
\begin{tabular}{lrrrrrr}
\toprule
& \multicolumn{3}{c}{\textbf{Share of the bound}} & \multicolumn{3}{c}{\textbf{Correction hybrid error}} \\
\cmidrule(lr){2-4}\cmidrule(lr){5-7}
\textbf{Model} & \textbf{1 GPU} & \textbf{2 GPUs} & \textbf{4 GPUs} & \textbf{1 GPU} & \textbf{2 GPUs} & \textbf{4 GPUs} \\
\midrule
Gemma 4 26B & 85\% & 57\% & 35\% & 37.2\% & 19.9\% & 10.7\% \\
Qwen3-32B & 79\% & 70\% & 60\% & 24.5\% & 20.6\% & 28.5\% \\
\bottomrule
\end{tabular}
\end{center}
\end{table}

\paragraph{Baselines on our runs.} WattGPU's predictions barely change between the two GPUs of batch 2. On the runs of batch 2 that the baselines cover, bandwidth scaling from our A100 runs is more accurate than the correction hybrid and the calibrated roofline without a measured run (Table~\ref{tab:secondbase} in Appendix~\ref{app:tables}). It shows no significant difference from the roofline TPOT, though its median error is 16.3 points lower (95\% interval 22.9 points lower to 2.9 points higher). Its 99th percentile, however, is several times the roofline TPOT's. GenZ at its default efficiency underestimates latency on every run of the three Llama deployments it covers, with a median error of 34\% against 26\% for the roofline TPOT. Scaled by the factor fitted on the training runs, it overestimates latency on every run, with a median error of 60\% against 34\% with its default efficiency. On batch 3, bandwidth scaling from the most similar measured GPU has a lower median error than the roofline TPOT and every method trained on InferenceX, but a 90th percentile above 70\%. The baselines on batch 1 and the scores on its 1k/8k runs are given in Appendix~\ref{app:batch1}.

\paragraph{Runs faster than the bound.} On the RTX PRO 6000, seven Gemma 4 runs are faster than the roofline TPOT. So are ten more Gemma 4 runs on the A100, RTX A6000, H100 SXM and L40S across batches 1 and 2. No run of any other model is faster than the bound. The cause is Gemma 4's router. Our roofline assumes that each token picks experts at random. For the benchmark's random prompts, however, a batch of requests uses about half as many distinct experts per layer as this assumption gives, so each step reads fewer weights. The datasheet bandwidth is not the cause, since a kernel that only reads a 4~GiB buffer from memory reaches 95\% of the RTX PRO 6000's datasheet bandwidth and no more. We measured the routing after scoring batch 1, and did not change the methods.

\subsection{One measured run on the target GPU}\label{sec:res-onerun}
We report how much one measured run on the target GPU lowers error, in cross-validation and in the blind tests on batches 2 to 4. The same setting on the MI350X and on SGLang is reported in Section~\ref{sec:res-other}.

\paragraph{Cross-validation.} One measured run on the target GPU removes much of the extra error that zero-shot prediction makes at the levels that hold out more (Table~\ref{tab:fewshot}). It helps most on the newer generation, where the zero-shot error is largest. There it cuts the calibrated roofline's error by more than half and makes it the most accurate method. At the GPU-family level, the run lowers the error of both the correction hybrid and the calibrated roofline. At the near-GPU level, the hybrid's median error with one run is comparable to its error without one, since its training data already holds close relatives of the held-out GPU. Its 90th percentile falls. Adding a second run, with a long prompt, lowers the median error by a further 1.7 to 2.7 points for the correction hybrid and 1.5 to 1.9 points for the calibrated roofline. The gain from one run agrees with the results of methods that measure on the target GPU before predicting \citep{xu2026aiconfigurator,raina2026inferasim,zhang2026kernelscale}.

\begin{table}[!htbp]
\caption{\textbf{One or two measured runs on the target GPU.} Median TPOT error in percent (90th percentile), at the levels with an unseen GPU, after rescaling each method's predictions by its error on one run per GPU, GPU count and model (1k/1k at concurrency near 8), or on two runs (adding 8k/1k at concurrency near 64). The calibration runs are not scored, so the None columns differ slightly from Table~\ref{tab:results}. Bold marks the lowest median in each row.}\label{tab:fewshot}
\begin{center}
\small
\begin{tabular}{lrrrrrr}
\toprule
& \multicolumn{3}{c}{\textbf{Correction hybrid}} & \multicolumn{3}{c}{\textbf{Calibrated roofline}} \\
\textbf{Level} & \textbf{None} & \textbf{One run} & \textbf{Two runs} & \textbf{None} & \textbf{One run} & \textbf{Two runs} \\
\midrule
Near GPU & 11.7 (43) & 11.3 (33) & \textbf{9.6} (29) & 24.3 (63) & 12.6 (40) & 11.0 (34) \\
GPU family & 19.6 (57) & 14.1 (42) & \textbf{11.4} (35) & 26.1 (71) & 13.2 (41) & 11.7 (36) \\
Newer generation & 25.3 (95) & 15.2 (51) & 12.6 (39) & 32.8 (77) & 11.7 (46) & \textbf{9.8} (37) \\
\bottomrule
\end{tabular}
\end{center}
\end{table}

\paragraph{Blind tests.} On batch 2, one measured run per GPU, GPU count and model brings the median error of every method rescaled by that run below 10\%. With one run, the roofline TPOT is comparable to the correction hybrid and more accurate than the calibrated roofline. With two runs, it is more accurate than the correction hybrid and comparable to the calibrated roofline. These results suggest that its shape across concurrency and lengths is close to the measured shape, and that what it misses is mostly one factor per GPU and model. The fitted methods also carry a learned shape, which differs from the measured shape on these GPUs.

On batch 3, one measured run brings the roofline TPOT's median error below 10\% on each of the three GPUs. With that run, every method's median error is below 8\%. Rescaled by one run, the roofline TPOT is comparable to both correction hybrids and to the calibrated roofline rescaled by the same run. With one measured run, the correction hybrids trained with and without batches 1 and 2 are comparable. Without a run, the correction hybrid trained with batches 1 and 2 is 6 points less accurate than the roofline TPOT with one run. When the target model has no measured run on the GPU, rescaling by a run of the most similar model on that GPU gives an error within three points of rescaling by the target's own run, for every method. Borrowing a run from the most similar GPU cuts the error of both methods trained on InferenceX by more than half. All five hypotheses hold by their median differences (Table~\ref{tab:hypotheses}). The roofline TPOT with one run shows no significant difference from bandwidth scaling under H3. Under H4, a run borrowed from the most similar GPU gives the roofline TPOT a median error 5.7 points lower than with no run, with no significant difference (95\% interval 11.3 points lower to 1.1 points higher).

On batch 4, the roofline TPOT rescaled by one run has a median error of 3.8\% on the new families, so H1 holds. Pooled over all NVIDIA check runs, one run brings the median error of every method rescaled by that run below 10\%. The median error of the roofline TPOT rescaled by one run is within 2 points of the lowest on every batch where it was tested (Table~\ref{tab:main}), apart from the MI350X with AITER kernels, where it is 7 points above it (Table~\ref{tab:mi350x}). The calibration is weaker where the KV cache cannot hold every concurrent request. On such check runs of batches 2 to 4, the roofline TPOT rescaled by one run underestimates TPOT by a median of 4\%, against an overestimate of 2\% on the other runs. Output throughput per GPU derived from the roofline TPOT rescaled by one run has a median error of 2.0 to 5.8\% on every NVIDIA blind test (Appendix~\ref{app:ttft}).

\begin{table}[!htbp]
\caption{\textbf{Hypotheses on batch 3.} Fixed before the first run. Each difference is in median TPOT error, in points, with a 95\% interval resampling GPU and model groups; a negative value favours the first method. A hypothesis holds when its median difference is below zero, as fixed in the scoring script. H3 lists the zero-shot methods whose error is closest to that of the roofline TPOT with one run; every other difference and interval lies below zero. H5 is scored on the 30 runs whose model has a similar model measured on the same GPU.}\label{tab:hypotheses}
\begin{center}
\small
\begin{tabular}{llr}
\toprule
\textbf{Hypothesis} & \textbf{Comparison} & \textbf{Result} \\
\midrule
H1 & Roofline TPOT with one run, median error & 5.5\% \\
H2 & Against the constant baseline & $-$15.2 ($-$19.8 to $-$10.3) \\
H3 & Against bandwidth scaling & $-$4.2 ($-$8.3 to +2.3) \\
 & Against the roofline TPOT, zero-shot & $-$12.1 ($-$15.0 to $-$9.0) \\
 & Against the correction hybrid trained with batches 1 and 2, zero-shot & $-$6.0 ($-$10.9 to $-$1.1) \\
H4 & Correction hybrid, run borrowed from a similar GPU, against zero-shot & $-$45.6 ($-$54.3 to $-$38.7) \\
 & Calibrated roofline, run borrowed from a similar GPU, against zero-shot & $-$41.5 ($-$53.6 to $-$27.1) \\
 & Roofline TPOT, run borrowed from a similar GPU, against zero-shot & $-$5.7 ($-$11.3 to +1.1) \\
H5 & Correction hybrid, run borrowed from a similar model, against zero-shot & $-$59.3 ($-$67.1 to $-$46.1) \\
 & Calibrated roofline, run borrowed from a similar model, against zero-shot & $-$48.1 ($-$59.7 to $-$31.2) \\
 & Roofline TPOT, run borrowed from a similar model, against zero-shot & $-$11.9 ($-$16.2 to $-$6.1) \\
\bottomrule
\end{tabular}
\end{center}
\end{table}

\subsection{Training with ServeRoofline-Bench}\label{sec:res-training}
We report how error changes when batches 1 and 2, from the train split of ServeRoofline-Bench, are added to training. We score this change on GPUs and models held out from our runs, in the blind tests on batches 3 and 4, and on held-out InferenceX runs. The methods trained with batches 1 and 2 are also scored on the MI350X and on SGLang (Section~\ref{sec:res-other}).

\paragraph{Held-out GPUs and models.} Adding batches 1 and 2 to training lowers the zero-shot error of the correction hybrid and the calibrated roofline on every held-out GPU and model (Table~\ref{tab:training}), and every 95\% interval on the difference lies below zero. On the RTX PRO 6000, where the methods trained on InferenceX alone overestimated latency on every run of batch 1, the correction hybrid's median error falls from 57\% to 21\%. Weighting InferenceX and our runs equally gives the same result. WattGPU, trained on the same runs, becomes less accurate on the A100, H100 SXM and Gemma 4, with no significant difference on the RTX PRO 6000 and Qwen3.5-9B. With one measured run, the change in the correction hybrid's median error across the twelve held-out GPUs and models ranges from 6 points lower to 7 points higher, the latter on Gemma 4, with a median of 1.3 points lower. On Gemma 4, the hybrid trained with batches 1 and 2 underestimates latency at concurrency up to 4 and overestimates it from 8, by about a fifth from 16. A calibration run cannot remove an error that changes with load. The overestimate fits the routing measured in batch 1 (Section~\ref{sec:res-share}), since the roofline assumes that a step reads more experts than it does, and the gap grows with the batch.

\begin{table}[!t]
\caption{\textbf{Training with ServeRoofline-Bench.} Median TPOT error in percent on held-out GPUs and models, for each method trained on InferenceX alone (IX) and on InferenceX with batches 1 and 2 (IX+B). A held-out GPU or model leaves training with all its runs, including InferenceX runs on H100 SXM. Zero-shot columns cover every held-out run. One-run columns rescale each method by its error on the 1k/1k run at concurrency 8 of each GPU, GPU count and model, and cover the other runs of our batches. The Qwen3 size fold has no one-run setting. The GPUs of batch 3 are not held out here, since they form the test split; Table~\ref{tab:third} scores the same methods on them blind. Bold marks the lower of each pair.}\label{tab:training}
\begin{center}
\resizebox{\linewidth}{!}{%
\begin{tabular}{llrrrrrrrrr}
\toprule
& & & \multicolumn{4}{c}{\textbf{Correction hybrid}} & \multicolumn{4}{c}{\textbf{Calibrated roofline}} \\
\cmidrule(lr){4-7}\cmidrule(lr){8-11}
& & & \multicolumn{2}{c}{\textbf{Zero-shot}} & \multicolumn{2}{c}{\textbf{One run}} & \multicolumn{2}{c}{\textbf{Zero-shot}} & \multicolumn{2}{c}{\textbf{One run}} \\
\cmidrule(lr){4-5}\cmidrule(lr){6-7}\cmidrule(lr){8-9}\cmidrule(lr){10-11}
\textbf{Held out} & & \textbf{Runs} & \textbf{IX} & \textbf{IX+B} & \textbf{IX} & \textbf{IX+B} & \textbf{IX} & \textbf{IX+B} & \textbf{IX} & \textbf{IX+B} \\
\midrule
Our GPU & A100 & 119 & 34.2 & \textbf{6.2} & 7.3 & \textbf{5.9} & 24.2 & \textbf{6.8} & 11.0 & \textbf{6.3} \\
 & RTX A6000 & 102 & 30.3 & \textbf{15.6} & 12.5 & \textbf{11.0} & 50.5 & \textbf{11.7} & 15.7 & \textbf{12.4} \\
 & RTX PRO 6000 & 51 & 57.2 & \textbf{21.3} & 7.1 & \textbf{4.6} & 47.1 & \textbf{10.0} & 11.3 & \textbf{4.6} \\
 & L40S & 139 & 39.4 & \textbf{7.2} & 5.3 & \textbf{5.1} & 36.7 & \textbf{5.2} & 11.8 & \textbf{3.9} \\
 & H100 SXM & 275 & 18.3 & \textbf{10.7} & \textbf{5.7} & 6.8 & 26.0 & \textbf{19.0} & 13.3 & \textbf{7.5} \\
\midrule
New model & Gemma 4 26B & 119 & 39.6 & \textbf{16.1} & \textbf{11.6} & 18.7 & 51.7 & \textbf{18.6} & \textbf{15.4} & 16.8 \\
 & Qwen3.5-9B & 153 & 48.4 & \textbf{11.3} & 6.1 & \textbf{4.4} & 50.1 & \textbf{8.5} & 6.8 & \textbf{5.3} \\
 & Qwen3-4B & 38 & 56.8 & \textbf{14.0} & \textbf{4.9} & 5.6 & 52.8 & \textbf{8.2} & 7.5 & \textbf{4.1} \\
 & Qwen3-8B & 34 & 44.5 & \textbf{3.5} & 4.3 & \textbf{3.1} & 47.5 & \textbf{11.2} & 5.5 & \textbf{1.7} \\
 & Qwen3-14B & 34 & 35.4 & \textbf{5.2} & 9.0 & \textbf{3.3} & 40.9 & \textbf{8.3} & 2.7 & \textbf{1.5} \\
 & Qwen3-32B & 34 & 23.8 & \textbf{5.9} & 6.8 & \textbf{2.3} & 40.6 & \textbf{11.4} & \textbf{3.2} & 5.7 \\
 & Llama 3.1 8B & 34 & 49.0 & \textbf{4.1} & \textbf{2.8} & 2.9 & 50.4 & \textbf{12.0} & 5.1 & \textbf{1.9} \\
\midrule
Qwen3 sizes & Qwen3-4B and 32B & 72 & 41.4 & \textbf{9.3} & -- & -- & 46.0 & \textbf{10.3} & -- & -- \\
\bottomrule
\end{tabular}}
\end{center}
\end{table}

\paragraph{Blind tests.} On batch 3, when the correction hybrid is trained with batches 1 and 2, its median error falls from 63\% to 11\%, against 18\% for the roofline TPOT, with no significant difference between the two (95\% interval $-$12.0 to +0.5 points). The calibrated roofline's median error falls from 53\% to 31\%. Both versions of WattGPU, trained on the same runs, show no significant difference between the two training sets. On the four new model families of batch 4, the median error of the correction hybrid trained with batches 1 and 2 is 45.1 points lower than that of the correction hybrid trained on InferenceX (95\% interval 41.8 to 58.0 points lower), so H8 holds. It is also below the roofline TPOT's. Batches 1 and 2 hold the RTX A6000, which uses the same GA102 chip as the A40, and the RTX PRO 6000, of the same generation as the RTX PRO 4500. The batch 4 runs on the A40 and RTX PRO 4500 therefore test new model families on GPUs close to measured ones.

\paragraph{Held-out InferenceX runs.} On held-out InferenceX runs, adding batches 1 and 2 to training lowers the correction hybrid's error by 2 to 4 points when the GPU family, the attention design or both are held out. The error stays comparable when only the GPU or the model is held out, and rises by 3 points when the newer generation is held out (Appendix~\ref{app:ixcheck}).

\subsection{Other engines, vendors and data}\label{sec:res-other}
We report the tests that change the GPU vendor, the serving engine or the source of the measurements, namely batch 4 on the AMD MI350X, batch 5 on SGLang and the external Watt Counts subset. Both the AMD and the SGLang tests show that the software stack changes the share of the bound.

\paragraph{Batch 4 on an AMD GPU.} We served the four new model families on the MI350X with vLLM's default kernels and with AMD's AITER kernels\footnote{\url{https://github.com/ROCm/aiter}}. vLLM leaves AITER off by default, while most InferenceX recipes that serve vLLM on AMD GPUs turn it on. With the default kernels, the runs reach a median share of the bound of 24\%. This share is close to that of the InferenceX runs. With these kernels, the correction hybrid trained on InferenceX alone is more accurate than the roofline TPOT (Table~\ref{tab:mi350x}). H1c does not hold, with a median error of 23\% for the roofline TPOT rescaled by one run. H8c does not hold. The hybrid trained with batches 1 and 2 shows no significant difference from the one trained on InferenceX alone (0.5 points higher, 95\% interval 19.1 points lower to 6.8 points higher). With AITER, the runs reach 43\% of the bound. With one measured run, the calibrated roofline and the hybrid trained with batches 1 and 2 have a lower median error with AITER than with the default kernels, falling from 37\% to 19\% for the calibrated roofline. The hybrid trained on InferenceX shows no significant difference, though its error is 8.5 points lower with AITER (95\% interval 23.0 points lower to 2.0 points higher). The roofline TPOT's error changes by less than 2 points. For every model, AITER shortens TPOT more on the 8k/1k runs at concurrency 16 and 64 than on any 1k/1k or 1k/8k run, to between 0.22 and 0.58 of the TPOT with the default kernels. On the 1k/1k runs of Granite 4.2 8B and MiniCPM5 2B, it changes TPOT by at most 21\% (Tables~\ref{tab:mi350x} and~\ref{tab:mi350xmodels} in Appendix~\ref{app:blind}).

\paragraph{Engine-controlled test on batch 5.} One measured run calibrates the roofline TPOT on SGLang, as it does on vLLM, and a vLLM run of the same model on the same GPU calibrates it for SGLang, so H9 and H10 both hold (Table~\ref{tab:fifth} in Appendix~\ref{app:blind}). The correction hybrid and the calibrated roofline trained on InferenceX overestimate latency on every SGLang run. On the vLLM runs of batch 5, the calibrated roofline does so on every run and the hybrid on all but one. The vLLM runs of batch 5 reproduce the TPOT of batch 2's runs within 4\%.

Each model has a single deployment on each engine. On Gemma 4, the roofline TPOT and the calibrated roofline rescaled by one run have median errors of 48\% and 23\% with SGLang, and 25\% and 11\% with vLLM (Table~\ref{tab:fifthmodels}). On the other models, both have median errors of 7\% or less. On SGLang, Qwen3-8B and Llama 3.1 8B run within 8\% of their vLLM TPOT at every setting, so for the hybrid trained with batches 1 and 2 these runs are close to its training runs. Its error is 2\% on Qwen3-8B, 3\% on Llama 3.1 8B, 3\% on Qwen3-32B and 26\% on Gemma 4. On Qwen3-32B and Gemma 4 together, the hybrid trained with batches 1 and 2 has a median error of 5\%, against 23\% for both the roofline TPOT and the hybrid trained on InferenceX. Batches 1 and 2 hold only vLLM runs. The hybrid carries what it learns from them to SGLang, and its error there falls from 46\% to 3\%. The calibrated roofline learns a separate efficiency for each engine, so its error on SGLang stays at about 80\% (Table~\ref{tab:fifth}). With our settings, SGLang gives most of the KV cache to Gemma 4's sliding-window layers and decodes two or three 8k-token requests at a time. After scoring batch 5, we served Gemma 4 on SGLang once more with the radix cache on. SGLang then splits the cache by its default ratio, and the roofline TPOT with one run has a median error of 20\% on Gemma 4, against 48\% with the radix cache off and 25\% on vLLM (Tables~\ref{tab:fifthmodels} and~\ref{tab:radix}). This suggests that, for Gemma 4, the engine changes the share of the bound more through its settings than through its kernels.

\paragraph{External test.} On the Watt Counts subset, measured one request at a time, the correction hybrid is 11 points more accurate than the roofline TPOT at the median (Table~\ref{tab:wattcounts}). The calibrated roofline is less accurate than both. The hybrid is less accurate on the H200, the one GPU of the subset that is in training, than on the seven GPUs absent from it. The signed error, computed after the test from the same predictions, shows that the correction hybrid overestimates latency on 87\% of runs and the roofline TPOT underestimates it on almost all. These runs come close to the bound, at a median share of the bound of 75\%. The correction hybrid trained on InferenceX has a median error of 14\% on them, which the share of the bound alone does not account for.

\begin{table}[!htbp]
\caption{\textbf{External test.} The Watt Counts subset, one request at a time on one GPU, for dense models. Median error against the measured latency, in percent, with the bias in parentheses. Bias is the median ratio of predicted to measured latency, minus one, so a positive value means an overestimate; it was computed after the test from the same predictions. The GPU in training is the H200. Bold marks the lowest median in each row.}\label{tab:wattcounts}
\begin{center}
\begin{tabular}{lrrrr}
\toprule
\textbf{Rows} & \textbf{Count} & \textbf{Correction hybrid} & \textbf{Calibrated roofline} & \textbf{Roofline TPOT} \\
\midrule
All & 975 & \textbf{13.8} (+13) & 57.7 (+58) & 25.0 (-25) \\
GPU in training & 155 & 54.9 (+55) & 105.4 (+105) & \textbf{37.3} (-37) \\
GPU absent from training & 820 & \textbf{11.1} (+10) & 54.9 (+55) & 23.6 (-24) \\
\bottomrule
\end{tabular}
\end{center}
\end{table}

\section{ServeRoofline}\label{sec:tool}
We release ServeRoofline, an open-source tool that applies our methods to estimate the TPOT of a deployment before it is measured. It reads the model from a Hugging Face identifier or a config.json, and covers the models of ServeRoofline-Bench and dense, sliding-window, linear-attention and Mamba-2 hybrid designs, but not the mixture-of-experts designs of the InferenceX models. It reads the GPU from a table of the GPUs in this study or from the GPU's datasheet. For each concurrency, it returns the roofline TPOT, the prediction of the correction hybrid trained on InferenceX and batches 1 and 2 of ServeRoofline-Bench, and the number of requests the KV cache holds at once. It also names the test in this paper closest to the target, says what that test checks, and gives the median error of each method there (Table~\ref{tab:main}). Of the correction hybrid and the roofline TPOT, the tool recommends the one that was more accurate in that test, or the roofline TPOT when the two are within a point. Given the result of one \texttt{vllm bench serve} run of the same model on the target GPU, with the same GPU count and precision and from either engine, it rescales the roofline TPOT by that run. Run on the same inputs, ServeRoofline reproduces the predictions of both hybrids and of the roofline TPOT on batches 2 to 5, and the one-run errors of batch 5 (H9 and H10). We describe in Appendix~\ref{app:tool} how it matches a target to a test, the serving settings it assumes, and how it checks whether vLLM will start the model.

\section{Limitations}\label{sec:limitations}
Our runs follow the conventions of InferenceX, so that they are comparable with its runs: single-turn requests with synthetic prompts built from consecutive token IDs, and prefix caching off. For training and cross-validation, we use only the InferenceX runs that our roofline models, on one node and without speculative decoding, and leave aside its speculative-decoding, disaggregated and agentic-trace runs (Table~\ref{tab:rows}). Workloads that reuse cached prefixes, such as multi-turn chats and agents, are therefore not covered. Synthetic prompts may also route tokens to experts differently from real text; on them, a batch of Gemma 4 requests uses fewer experts than our roofline assumes (Section~\ref{sec:res-share}). AMD GPUs are fewer than NVIDIA GPUs in both sources, with three of the seven GPUs in InferenceX (MI300X, MI325X and MI355X) and one of the eleven in our measurements (MI350X). Our blind tests are smaller than the InferenceX data, with 15 to 45 runs in each test of batches 3 to 5. The direction is the same in every blind test on NVIDIA GPUs, where corrections trained on InferenceX overestimate latency on 70 to 100\% of runs. We estimate median TPOT, the measured counterpart of the time of one decode step that the roofline bounds. First-token time, end-to-end latency and throughput are briefly discussed in Appendix~\ref{app:ttft}. Tail latency depends on queueing and scheduling, which our roofline does not model, and we leave it to future work. Finally, a correction trained on InferenceX overestimates latency on deployments that run closer to the bound than its training runs, and a deployment's share of the bound is known only once it runs, which one short run on the target provides.

\Needspace{8\baselineskip}
\section{Conclusions and Future Work}
We asked which estimate of TPOT to use when the GPU, the model or the deployment's configuration differs from the training data, and how much one measured run on the target GPU improves it. To answer this, we measured prediction error at six hold-out levels over GPUs, GPU families, models and attention designs, and in blind tests on five batches of our own measurements. The hybrids and the calibrated roofline learn how much slower than its roofline TPOT a deployment runs. In our tests, the learned gap was accurate for targets that reach a share of the bound similar to that of the training runs, and the error was larger where runs came closer to the bound. Most of our runs came closer to the bound than the InferenceX runs, and on them corrections trained on InferenceX alone overestimated latency. The ranking of methods therefore depends on what is unseen in training, and no single held-out split should decide between them.

\paragraph{What to use when.} For someone choosing hardware, a correction trained on InferenceX overestimated the latency of deployments on one or two NVIDIA GPUs, which would lead them to provision more hardware than needed. Away from the training data, the better estimate differed with the share of the bound the target reached. Our results suggest the following choices:
\begin{itemize}[topsep=4pt,itemsep=3pt,parsep=0pt]
\item Near the training data, the correction hybrid is more accurate than the calibrated roofline and comparable to gradient boosting. Across vendors, it names the faster of two GPUs at least as often as the calibrated roofline and more often than the spec-sheet rule. Within one vendor, the spec-sheet rule is enough, apart from the newer generation.
\item Our runs on one or two NVIDIA GPUs reach a larger share of the bound than the InferenceX runs. On them, the more accurate estimate is a correction also trained on similar deployments, where such deployments were measured, and the roofline TPOT alone otherwise. Trained on InferenceX and batches 1 and 2 of ServeRoofline-Bench, the correction hybrid had a lower median error than the roofline TPOT on every NVIDIA test where it was scored, significantly on all but batch 3, including SGLang, where it has 5\% on the two models whose runs differ most from its training runs.
\item With vLLM's default kernels, the MI350X runs reach a share of the bound closer to that of the InferenceX runs. There, a correction trained on InferenceX alone is more accurate than the roofline TPOT, and adding batches 1 and 2 to training makes no significant difference.
\item One short run on the target GPU shows how close the deployment runs to the bound. Rescaling the roofline TPOT by that run avoids most of the error of a correction trained on InferenceX on every NVIDIA test, while on the MI350X its error stays at 22 to 23\% (Section~\ref{sec:res-other}).
\end{itemize}

ServeRoofline-Bench, the audited settings of the InferenceX runs, the predictions of our methods and the ServeRoofline tool are released so that other estimators can be scored under the same protocol. In the future, we would like to build on the first estimate of first-token time in Appendix~\ref{app:ttft} by modelling the queueing and scheduling it depends on, and to measure mixture-of-experts models on real prompts, whose routing may differ from that of the benchmark's random prompts.

\section*{Acknowledgments}

This work was supported by Research Ireland's Rinn AI, under grant no. 23/RC/13506.

\clearpage
\bibliography{main}
\bibliographystyle{tmlr}

\clearpage
\appendix
\section{Released datasets in detail}\label{app:datasets}
This appendix describes how each batch of ServeRoofline-Bench was measured, what ServeRoofline-InferenceX-Audit holds, and how the datasets are meant to be used.

\paragraph{Batch 1.} We served Llama 3.3 70B \citep{dubey2024llama3}, Gemma 4 26B \citep{elabd2026gemma4} and Qwen3.5-9B \citep{qwenteam2026qwen35} with vLLM 0.32.0 \citep{kwon2023vllm} on A100, RTX A6000 and RTX PRO 6000 GPUs, in 16 setups of model, GPU type and GPU count, each on its own server. Every setup ran nominal prompt and output lengths of 1k/1k and 8k/1k tokens at concurrency 1 to 64, after one warm-up run, and a later server for each setup ran 1k/8k at concurrency 1, 8 and 64. Lengths are drawn from 0.8 to 1.0 of the nominal length. As in InferenceX, prompts are synthetic. The random dataset of \texttt{vllm bench serve} builds each prompt from consecutive token IDs of the vocabulary. Six more servers on A100 and RTX A6000 repeated two of these settings three times each, to measure noise on one server and between servers. Three servers on RTX A6000 repeated them under two GPU drivers. Gemma 4's mixture-of-experts layers ran Triton kernels on all three GPUs. Llama ran Marlin FP8 kernels on the A100 and RTX A6000, and native FP8 kernels on the RTX PRO 6000.

\paragraph{Batch 2.} We served Qwen3 4B, 8B, 14B and 32B \citep{yang2025qwen3}, Llama 3.1 8B \citep{dubey2024llama3} and the three models of batch 1 on H100 SXM and L40S GPUs rented from a cloud provider, with the runner, vLLM version and settings of batch 1, at 1k/1k, 8k/1k and 1k/8k tokens. Qwen3-32B, Gemma 4 and Llama 3.3 70B ran on two L40S GPUs, which communicate through host memory. On H100 SXM and L40S, Qwen3-8B and Qwen3.5-9B repeated two settings three times on a fresh server, as in batch 1. Every GPU passed a full-load clock check before measuring, and runs on a host that throttled under load are excluded. Llama 3.3 70B on two L40S has 16 settings, without 1k/8k at concurrency 64. Its cache holds about four requests, so that setting would run the same batch as concurrency 8. Each run records its host's driver, power limit and GPU link.

\paragraph{Batch 3.} We served Qwen3-4B, Qwen3-8B and Llama 3.1 8B on one RTX 4090, L4 or RTX 5090 GPU from the same provider, with the runner and settings of batch 2, at seven settings, 1k/1k at concurrency 1, 8 and 64, 8k/1k at 2, 16 and 64, and 1k/8k at 8. Qwen3.5-9B does not start under the shared settings on the RTX 4090, where vLLM runs out of memory while allocating its cache, or on the RTX 5090, where fewer state blocks fit than the 1,024 concurrent sequences vLLM allows. We therefore excluded it on all three GPUs. On each GPU, Qwen3-8B repeated its 1k/1k run at concurrency 8 three times on a fresh server to measure noise. Every GPU passed the same clock check.

\paragraph{Batch 4.} We served Granite 4.2 8B\footnote{\url{https://hf.co/ibm-granite/granite-4.2-8b}}, OLMo 3 7B\footnote{\url{https://hf.co/allenai/Olmo-3-7B-Instruct}} and MiniCPM5 2B\footnote{\url{https://hf.co/openbmb/MiniCPM5-2B}} on one A40 or RTX PRO 4500 GPU, Nemotron 3 Nano 4B\footnote{\url{https://hf.co/nvidia/NVIDIA-Nemotron-3-Nano-4B-BF16}} and Qwen3-32B in FP8 on one H100 SXM, and Qwen3-32B and Gemma 4 on two and four H100 SXM GPUs, from the same provider, with the runner, serving settings and seven benchmark settings of batch 3. On the two- and four-GPU servers, every pair of H100 GPUs is connected by NVLink, which we checked before measuring. Nemotron 3 Nano 4B ran only on one H100 SXM, as fixed in the protocol before batch 4. Before batch 4, we extended the roofline to its Mamba-2 layers, whose decode step reads and writes a fixed-size state per request instead of a growing cache. OLMo 3 7B was served with a chat template that joins messages as plain text, since vLLM 0.32.0 does not start with its own template. The template does not affect the benchmark, which sends plain completions. Granite 4.2 8B repeated its 1k/1k run at concurrency 8 three times on a fresh server on each GPU. Every GPU passed the clock check.

\paragraph{Batch 4 on the MI350X.}\label{app:mi350x} We served the four new model families on one MI350X with the vLLM project's ROCm image of vLLM 0.32.0, with the serving settings and seven benchmark settings of the other runs of batch 4. As for the other GPUs of batch 4, we take the MI350X's memory capacity as the size the driver reports. With AITER, vLLM also uses its AITER attention backend. The default runs of all four models and the AITER runs of Granite 4.2 8B, MiniCPM5 2B and Nemotron 3 Nano 4B ran on one GPU, and the AITER runs of OLMo 3 7B on a second GPU of the same type, so the comparison of OLMo 3 7B's default and AITER runs also includes any difference between the two GPUs. Every benchmark completed with no failed request. Nemotron 3 Nano 4B's server reports no tuned configuration of its Mamba-2 state update for this GPU.

\paragraph{Batch 5.}\label{app:batch5} We served Qwen3-8B, Llama 3.1 8B, Qwen3-32B and Gemma 4 26B at the revisions of batch 2 on one H100 SXM from the provider of batches 2 and 4, with SGLang 0.5.22, and Qwen3-8B, Llama 3.1 8B and Gemma 4 26B again with vLLM 0.32.0, alternating engines model by model. The requests come from \texttt{vllm bench serve}, which sends them to a server over its OpenAI-compatible API and records the timing of every token. We use it for both engines, as InferenceX uses one client for all of its engines, so the vLLM and SGLang runs receive identical requests and are timed the same way. SGLang's settings match vLLM's where the engines allow, with a context of 12,288 tokens, prefix caching (the radix cache in SGLang) off, prefill chunks of 8,192 tokens, and scheduling overlapped with execution. SGLang's memory fraction of 0.85 covers weights and cache, while vLLM's 0.9 also covers activations and CUDA graphs. For the three dense models, the KV cache SGLang allocates is within 4\% of vLLM's, using batch 2's vLLM run for Qwen3-32B (Table~\ref{tab:fifthmodels}). SGLang caps running requests at 64, the highest concurrency of any setting, since at vLLM's cap of 1,024 it would reserve more sliding-window cache for Gemma 4 than the GPU holds. Qwen3-8B repeated its 1k/1k run at concurrency 8 three times on a fresh server of each engine, and the three repeats differ by at most 0.1\%. Every benchmark of batch 5 completed with no failed request.

With prefix caching off and a running cap set, SGLang 0.5.22 sizes Gemma 4's sliding-window cache for the worst case at the cap, 64 requests that each hold a 1,024-token window and a 128-token eviction margin, plus two prefill chunks of 8,192 tokens. The full-attention layers get what remains, 23,745 tokens against vLLM's 91,042. Most InferenceX recipes that serve SGLang also turn the radix cache off (74 of 90 recipe versions in our snapshot). With the radix cache on, SGLang splits its cache at its default ratio of 0.8 sliding-window tokens per full-attention token, which gives 102,835 full-attention tokens. Our prompts share no prefix, and the radix cache reused 46 tokens over the whole run.

\begin{table}[!htbp]
\caption{\textbf{Gemma 4 on SGLang, with the radix cache off and on.} Median TPOT error in percent on the five check runs of Gemma 4 served with SGLang. The radix cache is off as in batch 5, with a full-attention KV cache of 23,745 tokens, or on in a run after batch 5 was scored, with 102,835 tokens. Methods, training sets and one-run rescaling as in Table~\ref{tab:fifth}.}\label{tab:radix}
\begin{center}
\small
\begin{tabular}{lrrrr}
\toprule
& \multicolumn{2}{c}{\textbf{Zero-shot}} & \multicolumn{2}{c}{\textbf{One run}} \\
\cmidrule(lr){2-3}\cmidrule(lr){4-5}
\textbf{Method} & \textbf{Off} & \textbf{On} & \textbf{Off} & \textbf{On} \\
\midrule
Correction hybrid, IX & 43.5 & 29.2 & 6.9 & 2.8 \\
Correction hybrid, IX+B & 25.6 & 4.3 & 13.8 & 7.9 \\
Calibrated roofline, IX & 136.3 & 110.9 & 23.2 & 6.3 \\
Calibrated roofline, IX+B & 133.7 & 107.0 & 22.5 & 5.5 \\
Roofline TPOT & 54.8 & 17.7 & 47.9 & 19.6 \\
WattGPU, as described & 97.6 & 50.6 & -- & -- \\
\bottomrule
\end{tabular}
\end{center}
\end{table}

\paragraph{Reference runs.} Alongside batch 3, our own servers ran Qwen3 4B, 8B, 14B and 32B, Llama 3.1 8B and Qwen3.6-35B-A3B on A100 GPUs, and the first five of these on an RTX PRO 6000, at the seven settings of batch 3. Qwen3-8B repeated two settings three times on a fresh RTX PRO 6000 server. Qwen3.6-35B-A3B does not start on the RTX PRO 6000 under the shared settings. These runs are never scored, and those on the RTX PRO 6000, the measured GPU most similar to the RTX 5090, supply its borrowed calibration run.

\paragraph{What each run records.} Every request is kept, with its token counts, first-token time, inter-token latencies and TPOT. Two flags mark requests to exclude when analysing first-token time. One marks requests in the first wave at each concurrency, which queue together for prefill. The other marks stalls, first-token times over three times the run's median outside that wave. The dataset also includes each server's settings, the settings vLLM resolved at start-up, package versions, a neutral label for the machine, its GPU driver version, and samples of GPU utilisation, memory and power. Generated text and model weights are not included.

\paragraph{ServeRoofline-InferenceX-Audit.} For the 3,286 InferenceX runs we use, this dataset holds the settings found by the recipe audit, namely memory fraction, cache precision, running cap and length scaling, with the running batch they imply and the cache capacity from server logs where one survives. It holds no measured values. Each run carries a hash of its median TPOT instead, and our code rebuilds the measured values from InferenceX, stopping on any run that is missing or has changed.

\paragraph{Intended use.} ServeRoofline-Bench is a benchmark for estimators and not a hardware comparison. InferenceX mainly covers recent data-centre GPUs, from H100 to B300 and from MI300X to MI355X, with large models and tuned recipes, and the records we use hold summary statistics for each run. The InferenceX snapshot we use does not include A100, RTX A6000, A40, L40S, L4, RTX 4090, RTX 5090, RTX PRO 4500 or MI350X, and includes RTX PRO 6000 for one large model only, in eight runs that we leave out of training (Table~\ref{tab:rows}). ServeRoofline-Bench adds these data-centre, workstation and consumer GPUs, and serves mostly smaller models on one or two GPUs, all under one set of serving settings. The H100 SXM serves as a control shared with InferenceX. InferenceX runs its H100 and H200 GPUs in 8-GPU HGX and DGX servers, which hold SXM modules, and the A100 of batch 1 is the 80~GB SXM module. Our RTX PRO 6000 is the Blackwell Server Edition. ServeRoofline-InferenceX-Audit lets others reproduce our evaluation, or score a new method at the same hold-out levels, without auditing the recipes again, and ServeRoofline-Predictions gives the predictions to compare against.

\begin{table}[!htbp]
\caption{\textbf{Snapshot rows.} Every row of the snapshot, by use or first reason for exclusion.}\label{tab:rows}
\begin{center}
\begin{tabular}{lr}
\toprule
\textbf{Rows} & \textbf{Count} \\
\midrule
Used & 3,286 \\
Speculative decoding & 1,917 \\
Disaggregated prefill and decode & 1,406 \\
Agentic traces & 1,264 \\
GPU without specifications & 17 \\
Eager mode or no CUDA graphs & 7 \\
Model without a roofline model & 7 \\
\midrule
Snapshot total & 7,904 \\
\bottomrule
\end{tabular}
\end{center}
\end{table}

\section{ServeRoofline in detail}\label{app:tool}
ServeRoofline's estimates assume the serving settings of our measurements (Appendix~\ref{app:datasets}), with prefix caching off, chunked prefill with an 8,192-token budget, a BF16 KV cache, no speculative decoding and tensor parallelism on one node. Our measurements use \texttt{vllm bench serve} on random prompts. A calibration run must use the same model, GPU, GPU count and precision as the estimate, and a run from the other engine is flagged.

\paragraph{Closest test.} If the model and GPU were measured together in the hybrid's training data, the tool matches the estimate to batch 5, the engine-controlled test, and for SGLang notes that two of its four models nearly repeat the hybrid's training runs, or to batch 4 on two and four H100 SXM when the model is split across two or more GPUs. Llama 3.3 70B is matched to cross-validation at the near-GPU level, since batch 5 does not serve it. A new AMD GPU is matched to the MI350X with vLLM's default kernels, and a model absent from the training data to the new model families of batch 4. Any other model from the training data is matched to batch 3. This includes a model on a GPU that is in the training data but not with that model, a case no test in this paper covers, and the tool then says so.

\paragraph{Start check.} Before a GPU is rented, ServeRoofline checks whether vLLM would start the model. The weights and one request of the given lengths must fit in 90\% of GPU memory, or for Llama 3.3 70B in the memory fraction of its InferenceX recipe. With SGLang, ServeRoofline checks only that the weights and one request fit in 85\% of GPU memory. A model with a fixed-size state per request, in linear-attention or Mamba-2 layers, also needs one state block for each of the 1,024 sequences the server may run, and vLLM refuses to start when fewer blocks fit. vLLM splits the layers into groups of equal size, gives every layer a page of one size, and makes each block from one page per layer of a group. ServeRoofline counts blocks the same way. From the cache memory vLLM reported, ServeRoofline reproduces the block counts of the two refusals of this kind in our measurements, 437 for Qwen3.5-9B on the RTX 5090 and 786 for Qwen3.6-35B-A3B on the RTX PRO 6000. The check sets aside 2.2~GiB for activations. This is the smallest amount vLLM reserved beside the weights and the cache in the start-up logs of our 118 vLLM servers, pilot servers outside the release included, where it ranges from 2.2 to 6.9~GiB with model and GPU. With it, the check agrees with every start and refusal of a model with a fixed-size state in our measurements, three refusals and seven starts, all on one or two GPUs. It applies to vLLM only.

\section{Compute peaks and memory}\label{app:peaks}
This appendix gives the cases of the roofline's rules and the inputs it takes from GPU and model specifications.

\paragraph{Compute peaks by precision.} Each matrix product with the weights runs at the dense peak the GPU publishes for the precision of its weights, and a GPU that publishes none for that precision uses the next wider one it supports. The A100, RTX A6000 and A40 have no FP8 units, and vLLM serves FP8 weights on them with weight-only kernels, so these weights run at the BF16 peak. Hopper and CDNA 3 GPUs have no FP4 units, so FP4 weights on them run at the FP8 peak, as do the INT4 weights of Kimi-K2.5, since no GPU publishes an INT4 peak. The B200, B300, MI350X and MI355X run FP4 weights at their FP4 peaks. Matrix products between activations, such as attention scores, run at the BF16 peak, and the output head of FP8 and FP4 checkpoints is held in BF16, as their checkpoint headers show. NVIDIA gives the B200 and B300 figures for eight GPUs with sparsity, so each GPU takes one sixteenth. NVIDIA's RTX PRO Blackwell whitepaper \citep{nvidia2025rtxpro} gives the FP8 rate of the RTX PRO 6000 Workstation Edition, which shares our Server Edition's chip, as 1,007.6~TF dense and 2,015.2~TF with sparsity. The 2,000~TF on the Server Edition's page is the sparse rate, so its dense FP8 peak is 1,000~TF. The learned methods read each GPU's BF16 peak as a feature. As a check, each GPU can instead take its FP8 figure as its only peak, for every product and as the learned methods' feature. The roofline TPOT then has a median error of 29\% on batch 2 and 20\% on batch 3, against 26\% and 18\% with peaks by precision. The correction hybrid trained with batches 1 and 2 has 15.0\% on batch 3, against 11.5\%. In cross-validation, the correction hybrid then remains more accurate than the calibrated roofline at the three GPU levels and is comparable to it at the model level. The calibrated roofline is then more accurate at the attention-design level, where the two are comparable with peaks by precision, and there is no significant difference at the hardest level.

\paragraph{Accumulation on the RTX 4090 and RTX 5090.} NVIDIA lists the tensor figures of these two GPUs with FP16 and with FP32 accumulation, and the FP32-accumulate figure is half the FP16-accumulate figure. vLLM accumulates in FP32, since cuBLAS runs BF16 matrix products only with FP32 compute and vLLM's FP8 kernels for these GPUs use an FP32 accumulator, so we use the FP32-accumulate figures. With the FP16-accumulate figures, the correction hybrid trained with batches 1 and 2 has a median error of 6.4\% on batch 3 in place of 11.5\%, and the hybrid trained on InferenceX 57.8\% in place of 63.0\%. The roofline TPOT alone has 19.4\% in place of 17.6\%, and 5.0\% in place of 5.5\% with one run. The L4's runs are the same under both.

\paragraph{Weights and memory.} Each group of weights (attention, dense and shared feed-forward layers, routed experts and the output head) takes the bytes its checkpoint stores, scales included, as read from the checkpoint's safetensors headers. NVFP4 weights take 4.5 bits per value, MXFP4 weights 4.25 bits and MXFP8 weights 33/32 bytes. Some engines pad weight dimensions to a kernel's block size; the roofline counts the checkpoint's dimensions without this padding. Each InferenceX run takes the checkpoint its recipe serves, from the InferenceX configuration at the run's commit. With vLLM and SGLang, the weights held on each GPU are those the engine loads. The input embedding is split across GPUs, except under data-parallel attention, where each GPU holds it whole. An output head tied to the embedding is held once. The vision weights the engine loads are added, split across GPUs for Qwen3.5-9B and Qwen3.6-35B-A3B and held whole on each GPU for Gemma 4. For the InferenceX runs of Kimi-K2.5, Qwen3.5-397B and MiniMax-M3, the vision weights follow each run's engine and flags. vLLM holds none when it serves the language model only, and otherwise splits them across GPUs, or holds them whole with data-parallel encoding. SGLang splits them across the GPUs that share attention, TensorRT-LLM does not load them, and ATOM loads only Qwen3.5's, whole on each GPU. TensorRT-LLM and ATOM runs count the input embedding on every GPU and a tied output head twice. Memory is the total the driver reports. With vLLM, the KV cache takes the memory fraction of the total less the weights and 2.2~GiB for activations. With SGLang it takes the fraction less the weights alone, and a request is admitted only when its whole length fits in the cache. Gemma 4 holds about 0.5~GiB per GPU beyond its checkpoint, which the roofline does not model.

\section{Blind tests in detail}\label{app:blind}
This appendix gives the error of every method on each blind test, which Table~\ref{tab:main} summarises, for batch 1 (Table~\ref{tab:independent}), batch 2 (Table~\ref{tab:second}), batch 3 (Table~\ref{tab:third}), batch 4 (Table~\ref{tab:fourth}), the MI350X (Tables~\ref{tab:mi350x} and~\ref{tab:mi350xmodels}) and batch 5 (Tables~\ref{tab:fifth} and~\ref{tab:fifthmodels}). What was fixed before each batch, and the analyses added after it was scored, are listed in Table~\ref{tab:timeline}.

\begin{table}[!htbp]
\caption{\textbf{What was fixed before each batch.} For each batch, the GPUs it tested, what was fixed before its first run, and the analyses added after it was scored.}\label{tab:timeline}
\begin{center}
\small
\begin{tabular}{lp{0.15\linewidth}p{0.4\linewidth}p{0.29\linewidth}}
\toprule
\textbf{Batch} & \textbf{GPUs} & \textbf{Fixed before the first run} & \textbf{Analyses added after scoring, reported separately} \\
\midrule
1 & A100, RTX A6000, RTX PRO 6000 & Training data (InferenceX), GPUs and models, scoring plan & WattGPU baseline, 1k/8k runs, routing and bandwidth checks \\
2 & H100 SXM, L40S & The methods and their training data. The baselines and the one-run calibration were added after the main methods were scored on 8 of the 15 setups, and before any of their own predictions. The other 7 setups test them without that knowledge (Table~\ref{tab:second}) & No later analyses \\
3 & RTX 4090, L4, RTX 5090 & Training data of InferenceX with batches 1 and 2, five hypotheses, reference runs that supply a similar GPU & No later analyses \\
4 & H100 SXM, A40, RTX PRO 4500 & Three hypotheses, the new GPUs and models, roofline of Mamba-2 layers; the training data of batch 3 & No later analyses \\
4 & MI350X & Two hypotheses, a ROCm runner with the settings of batch 4; the training data of batch 3. Fixed after the NVIDIA runs of batch 4 were scored. AITER kernels on the same models, a descriptive check fixed before any AITER run & No later analyses \\
5 & H100 SXM & Two hypotheses, an SGLang runner with pinned packages and settings matched to vLLM's, checked by probes that measured nothing; the training data of batch 3 & Gemma 4 with SGLang's radix cache on \\
\bottomrule
\end{tabular}
\end{center}
\end{table}

\paragraph{Batch 2.} On the seven setups left out of the preliminary scoring, the medians rank the roofline TPOT, the correction hybrid and the calibrated roofline in the same order as on all 15 setups, without a measured run. The roofline TPOT's median error is 7.9 points lower than the correction hybrid's, with no significant difference (95\% interval 19.0 points lower to 8.3 points higher).

\begin{table}[!htbp]
\caption{\textbf{Blind test on batch 1.} Error of the methods trained on InferenceX on our measurements, on GPUs absent from training. WattGPU, as its paper describes it, is trained on the same 3,286 InferenceX runs as our methods. Median TPOT error, with 90th and 99th percentiles, in percent, with the lowest median of the three methods in bold. Bias is the correction hybrid's median ratio of predicted to measured TPOT, minus one, and Overestimated is the fraction of its predictions above the measured value.}\label{tab:independent}
\begin{center}
\resizebox{\linewidth}{!}{%
\begin{tabular}{llcrrrrrrr}
\toprule
& & & & \multicolumn{3}{c}{\textbf{Median TPOT error (90th, 99th percentile)}} & & & \\
\cmidrule(lr){5-7}
\textbf{GPU} & \textbf{Model} & \textbf{In training} & \textbf{Runs} & \textbf{Correction hybrid} & \textbf{Calibrated roofline} & \textbf{WattGPU} & \textbf{Roofline TPOT} & \textbf{Bias} & \textbf{Overestimated} \\
\midrule
\multirow{3}{*}{A100, RTX A6000} & Llama 3.3 70B & Yes & 42 & \textbf{8.4} (24, 45) & 20.2 (41, 54) & 57.3 (78, 89) & 45.5 & +4.0 & 60 \\
 & Gemma 4 26B & No & 56 & \textbf{31.0} (65, 78) & 38.9 (73, 103) & 46.4 (69, 76) & 40.2 & +29.0 & 89 \\
 & Qwen3.5-9B & No & 84 & 48.4 (60, 80) & 50.8 (70, 84) & \textbf{39.2} (76, 101) & 39.7 & +48.4 & 92 \\
\midrule
\multirow{3}{*}{RTX PRO 6000} & Llama 3.3 70B & Yes & 14 & 46.3 (54, 55) & \textbf{38.9} (40, 43) & 46.1 (56, 57) & 16.0 & +46.3 & 100 \\
 & Gemma 4 26B & No & 14 & 81.9 (115, 122) & 80.3 (123, 129) & \textbf{18.0} (42, 74) & 20.3 & +81.9 & 100 \\
 & Qwen3.5-9B & No & 14 & 60.6 (84, 89) & 56.4 (73, 77) & \textbf{25.6} (37, 49) & 22.3 & +60.6 & 100 \\
\midrule
All & & & 224 & 41.8 (69, 106) & \textbf{41.3} (75, 111) & 43.7 (72, 94) & 37.0 & +41.5 & 87 \\
\bottomrule
\end{tabular}}
\end{center}
\end{table}

\begin{table}[!htbp]
\caption{\textbf{Blind test on batch 2.} Median TPOT error in percent (90th percentile) on H100 SXM and L40S GPUs rented from a cloud provider, in 15 setups of eight models. Zero-shot columns score all 258 runs; Overestimated is the fraction of those runs predicted above the measured value. The calibration columns rescale each method by its error on one or two runs per GPU, GPU count and model, and score the 228 runs that are not calibration runs. The last two columns score the 7 setups left out of the preliminary scoring that preceded the baselines and the one-run calibration (118 runs, and 104 with one run). Bold marks the lowest median in each column.}\label{tab:second}
\begin{center}
\resizebox{\linewidth}{!}{%
\begin{tabular}{lrrrrrrrr}
\toprule
& \multicolumn{4}{c}{\textbf{Zero-shot}} & \multicolumn{2}{c}{\textbf{Calibrated}} & \multicolumn{2}{c}{\textbf{Last 7 setups}} \\
\cmidrule(lr){2-5}\cmidrule(lr){6-7}\cmidrule(lr){8-9}
\textbf{Method} & \textbf{H100 SXM (119)} & \textbf{L40S (139)} & \textbf{Both} & \textbf{Overestimated} & \textbf{One run} & \textbf{Two runs} & \textbf{Zero-shot} & \textbf{One run} \\
\midrule
Correction hybrid & 47.8 (64) & 39.4 (57) & 40.8 (61) & 95\% & 5.4 (17) & 4.6 (14) & 31.9 (52) & 5.5 (17) \\
Calibrated roofline & 59.3 (91) & 37.3 (62) & 46.9 (84) & 97\% & 5.9 (20) & 3.4 (13) & 38.2 (62) & \textbf{4.7} (21) \\
Roofline TPOT & \textbf{27.1} (43) & \textbf{24.1} (39) & \textbf{25.6} (41) & 2\% & \textbf{4.1} (25) & \textbf{3.0} (20) & \textbf{23.9} (41) & 4.9 (25) \\
WattGPU, as described & 83.0 (168) & 45.8 (75) & 55.1 (151) & 41\% & -- & -- & 52.3 (75) & -- \\
WattGPU, released & 42.2 (81) & 59.3 (78) & 54.3 (78) & 29\% & -- & -- & 60.2 (78) & -- \\
\bottomrule
\end{tabular}}
\end{center}
\end{table}

\begin{table}[!htbp]
\caption{\textbf{Blind test on batch 3.} Median TPOT error in percent (90th percentile) on the 45 check runs of RTX 4090, L4 and RTX 5090, which appear in no training data. Each method is trained on InferenceX alone (IX) or on InferenceX with batches 1 and 2 (IX+B). Overestimated is the fraction of runs predicted above the measured value. One run rescales each method by its error on the 1k/1k run at concurrency 8 for each GPU and model. GenZ covers 11 runs. Bold marks the lowest median in each column.}\label{tab:third}
\begin{center}
\resizebox{\linewidth}{!}{%
\begin{tabular}{lrrrrrr}
\toprule
& \multicolumn{4}{c}{\textbf{Zero-shot}} & \multicolumn{2}{c}{\textbf{One run}} \\
\cmidrule(lr){2-5}\cmidrule(lr){6-7}
\textbf{Method} & \textbf{IX} & \textbf{Overestimated} & \textbf{IX+B} & \textbf{Overestimated} & \textbf{IX} & \textbf{IX+B} \\
\midrule
Correction hybrid & 63.0 (83) & 96\% & \textbf{11.5} (20) & 78\% & 6.1 (20) & \textbf{4.2} (15) \\
Calibrated roofline & 53.0 (78) & 96\% & 31.1 (53) & 82\% & 6.2 (25) & 6.5 (26) \\
Roofline TPOT & 17.6 (33) & 0\% & -- & -- & \textbf{5.5} (20) & -- \\
WattGPU, as described & 38.0 (78) & 49\% & 40.8 (78) & 64\% & -- & -- \\
WattGPU, released & 38.4 (85) & 7\% & 48.2 (74) & 56\% & -- & -- \\
Bandwidth scaling & \textbf{9.7} (72) & 76\% & -- & -- & -- & -- \\
GenZ & 24.3 (48) & 0\% & -- & -- & -- & -- \\
Constant baseline & -- & -- & -- & -- & 20.7 (58) & -- \\
\bottomrule
\end{tabular}}
\end{center}
\end{table}

\begin{table}[!htbp]
\caption{\textbf{Blind test on batch 4.} Median TPOT error in percent on its check runs, 35 of four model families absent from all training data and 20 of Qwen3-32B and Gemma 4 on two and four H100 SXM GPUs. Each method is trained on InferenceX alone (IX) or with batches 1 and 2 (IX+B), as for batch 3. One run rescales each method by its error on the 1k/1k run at concurrency 8 for each GPU, GPU count and model. Overestimated is the fraction of new-family runs predicted above the measured value.}\label{tab:fourth}
\begin{center}
\small
\begin{tabular}{lrrrrrrrrr}
\toprule
& \multicolumn{5}{c}{\textbf{New model families}} & \multicolumn{4}{c}{\textbf{Two and four GPUs}} \\
\cmidrule(lr){2-6}\cmidrule(lr){7-10}
& \multicolumn{3}{c}{\textbf{Zero-shot}} & \multicolumn{2}{c}{\textbf{One run}} & \multicolumn{2}{c}{\textbf{Zero-shot}} & \multicolumn{2}{c}{\textbf{One run}} \\
\cmidrule(lr){2-4}\cmidrule(lr){5-6}\cmidrule(lr){7-8}\cmidrule(lr){9-10}
\textbf{Method} & \textbf{IX} & \textbf{Overestimated} & \textbf{IX+B} & \textbf{IX} & \textbf{IX+B} & \textbf{IX} & \textbf{IX+B} & \textbf{IX} & \textbf{IX+B} \\
\midrule
Correction hybrid & 55.5 & 100\% & 10.4 & 4.9 & 6.2 & 20.6 & 14.7 & 7.2 & 10.9 \\
Calibrated roofline & 43.6 & 100\% & 21.5 & 4.0 & 4.2 & 47.8 & 32.1 & 6.0 & 5.3 \\
Roofline TPOT & 25.3 & 0\% & -- & 3.8 & -- & 40.8 & -- & 6.2 & -- \\
WattGPU, as described & 49.1 & 40\% & -- & -- & -- & 24.4 & -- & -- & -- \\
\bottomrule
\end{tabular}
\end{center}
\end{table}

\begin{table}[!htbp]
\caption{\textbf{Batch 4 on the MI350X.} Median TPOT error in percent on the 20 check runs of the four new model families, served with vLLM's default kernels and with AITER kernels. Methods, training sets and one-run rescaling as in Table~\ref{tab:fourth}. Overestimated is the fraction of runs predicted above the measured value.}\label{tab:mi350x}
\begin{center}
\small
\setlength{\tabcolsep}{4pt}
\begin{tabular}{lrrrrrrrrrr}
\toprule
& \multicolumn{5}{c}{\textbf{Default}} & \multicolumn{5}{c}{\textbf{AITER}} \\
\cmidrule(lr){2-6}\cmidrule(lr){7-11}
& \multicolumn{3}{c}{\textbf{Zero-shot}} & \multicolumn{2}{c}{\textbf{One run}} & \multicolumn{3}{c}{\textbf{Zero-shot}} & \multicolumn{2}{c}{\textbf{One run}} \\
\cmidrule(lr){2-4}\cmidrule(lr){5-6}\cmidrule(lr){7-9}\cmidrule(lr){10-11}
\textbf{Method} & \textbf{IX} & \textbf{Overestimated} & \textbf{IX+B} & \textbf{IX} & \textbf{IX+B} & \textbf{IX} & \textbf{Overestimated} & \textbf{IX+B} & \textbf{IX} & \textbf{IX+B} \\
\midrule
Correction hybrid & 23.9 & 55\% & 24.4 & 33.1 & 30.7 & 44.7 & 100\% & 22.4 & 24.6 & 14.8 \\
Calibrated roofline & 51.9 & 55\% & 47.7 & 37.0 & 38.7 & 70.1 & 100\% & 62.2 & 18.9 & 21.8 \\
Roofline TPOT & 75.4 & 0\% & -- & 23.3 & -- & 55.9 & 0\% & -- & 21.7 & -- \\
WattGPU, as described & 107.9 & 80\% & -- & -- & -- & 156.5 & 100\% & -- & -- & -- \\
\bottomrule
\end{tabular}
\end{center}
\end{table}

\begin{table}[!htbp]
\caption{\textbf{AITER on the MI350X, by model.} Median share of the bound over the seven main runs of each model with vLLM's default kernels and with AITER, and the median ratio, over the seven settings, of TPOT with AITER kernels to TPOT with the default kernels. OLMo 3 7B ran with AITER on a second GPU of the same type.}\label{tab:mi350xmodels}
\begin{center}
\small
\begin{tabular}{lrrr}
\toprule
& \multicolumn{2}{c}{\textbf{Share of the bound}} & \textbf{TPOT ratio,} \\
\cmidrule(lr){2-3}
\textbf{Model} & \textbf{Default} & \textbf{AITER} & \textbf{AITER to default} \\
\midrule
Granite 4.2 8B & 41\% & 54\% & 0.92 \\
MiniCPM5 2B & 20\% & 25\% & 0.92 \\
Nemotron 3 Nano 4B & 23\% & 35\% & 0.68 \\
OLMo 3 7B & 24\% & 54\% & 0.45 \\
\midrule
All & 24\% & 43\% & 0.71 \\
\bottomrule
\end{tabular}
\end{center}
\end{table}

\begin{table}[!htbp]
\caption{\textbf{Batch 5 on a second serving engine.} Median TPOT error in percent on the check runs of four models served with SGLang (20 runs) and of the three of them served again with vLLM on the same server (15 runs). Each method is trained on InferenceX alone (IX) or with batches 1 and 2 (IX+B), as for batch 3; batch 2 holds vLLM runs of these models on the H100 SXM. One SGLang run and one vLLM run rescale each method by its error on the 1k/1k run at concurrency 8 of the same model, served with SGLang or with vLLM on the same server; under SGLang, the columns rescaled by a vLLM run cover the 15 runs of the three models served by both engines. Overestimated is the fraction of runs predicted above the measured value. Table~\ref{tab:fifthmodels} gives each model, and Table~\ref{tab:radix} a run of Gemma 4 with SGLang's radix cache on.}\label{tab:fifth}
\begin{center}
\small
\setlength{\tabcolsep}{3pt}
\begin{tabular}{lrrrrrrrrrr}
\toprule
& \multicolumn{7}{c}{\textbf{SGLang}} & \multicolumn{3}{c}{\textbf{vLLM}} \\
\cmidrule(lr){2-8}\cmidrule(lr){9-11}
& \multicolumn{3}{c}{\textbf{Zero-shot}} & \multicolumn{2}{c}{\textbf{One SGLang run}} & \multicolumn{2}{c}{\textbf{One vLLM run}} & \multicolumn{2}{c}{\textbf{Zero-shot}} & \textbf{One run} \\
\cmidrule(lr){2-4}\cmidrule(lr){5-6}\cmidrule(lr){7-8}\cmidrule(lr){9-10}\cmidrule(lr){11-11}
\textbf{Method} & \textbf{IX} & \textbf{Overestimated} & \textbf{IX+B} & \textbf{IX} & \textbf{IX+B} & \textbf{IX} & \textbf{IX+B} & \textbf{IX} & \textbf{Overestimated} & \textbf{IX} \\
\midrule
Correction hybrid & 46.3 & 100\% & 3.1 & 5.1 & 2.5 & 6.8 & 2.4 & 47.5 & 93\% & 6.3 \\
Calibrated roofline & 80.8 & 100\% & 78.6 & 6.4 & 6.6 & 8.6 & 21.9 & 66.2 & 100\% & 9.0 \\
Roofline TPOT & 29.3 & 10\% & -- & 4.2 & -- & 4.1 & -- & 27.1 & 7\% & 6.7 \\
WattGPU, as described & 91.7 & 85\% & -- & -- & -- & -- & -- & 102.6 & 100\% & -- \\
\bottomrule
\end{tabular}
\end{center}
\end{table}

\begin{table}[!htbp]
\caption{\textbf{Batch 5 by engine and model.} The KV cache each server allocated, in tokens of the full-attention layers, the median share of the bound over the seven main runs, and, for three methods trained on InferenceX and rescaled by one run on the same engine, the median TPOT error in percent on the five check runs of each model. The last column rescales the roofline TPOT on SGLang by the vLLM run of the same model, which for Qwen3-32B comes from batch 2 on another H100 SXM.}\label{tab:fifthmodels}
\begin{center}
\small
\setlength{\tabcolsep}{4pt}
\begin{tabular}{llrrrrrr}
\toprule
& & & & \multicolumn{3}{c}{\textbf{One run of the same engine}} & \textbf{One vLLM run} \\
\cmidrule(lr){5-7}\cmidrule(lr){8-8}
& & \textbf{KV} & \textbf{Share of} & \textbf{Correction} & \textbf{Calibrated} & \textbf{Roofline} & \textbf{Roofline} \\
\textbf{Engine} & \textbf{Model} & \textbf{cache} & \textbf{the bound} & \textbf{hybrid} & \textbf{roofline} & \textbf{TPOT} & \textbf{TPOT} \\
\midrule
SGLang & Qwen3-8B & 374,602 & 69\% & 4.2 & 6.6 & 4.3 & 4.0 \\
SGLang & Llama 3.1 8B & 423,539 & 71\% & 3.9 & 6.3 & 2.4 & 1.8 \\
SGLang & Qwen3-32B & 23,257 & 78\% & 4.4 & 3.4 & 3.3 & 1.1 \\
SGLang & Gemma 4 26B & 23,745 & 91\% & 6.9 & 23.2 & 47.9 & 45.7 \\
vLLM & Qwen3-8B & 385,440 & 71\% & 6.3 & 7.3 & 6.7 & -- \\
vLLM & Llama 3.1 8B & 438,208 & 74\% & 4.5 & 7.0 & 5.9 & -- \\
vLLM & Gemma 4 26B & 91,042 & 83\% & 9.8 & 10.9 & 24.8 & -- \\
\bottomrule
\end{tabular}
\end{center}
\end{table}

\FloatBarrier

\section{Batch 1: baselines and 1k/8k runs}\label{app:batch1}
No baseline below is fitted on batch 1.

\paragraph{WattGPU.} For the two new models on the RTX PRO 6000, a single deployment each, WattGPU has median errors of 18\% and 26\%, against 56\% or more for the correction hybrid and the calibrated roofline. For the known model on the A100 and RTX A6000, three deployments, its median error is 57\%, against 8\% for the correction hybrid and 20\% for the calibrated roofline. Its predictions vary little with the GPU. For the same runs, its predictions for the RTX PRO 6000 and for the A100 have a median ratio of 1.00, so it predicts much the same latency on every test GPU, which is close to the measured latency on the RTX PRO 6000 for the new models.

\paragraph{GenZ and bandwidth scaling.} GenZ and bandwidth scaling cover only Llama 3.3 70B in batch 1. On the A100 and RTX A6000, three deployments, the correction hybrid has a median error of 8\%, against 57\% for GenZ and 28\% for bandwidth scaling on the runs each covers. On the RTX PRO 6000, a single deployment, the roofline TPOT's median error is 10 points below GenZ's, 51 below bandwidth scaling's, 30 below the correction hybrid's and 23 below the calibrated roofline's.

\paragraph{1k/8k runs.} At 1k/8k (Table~\ref{tab:longout}), the correction hybrid overestimates latency on at least nine in ten runs of the two new models.

\begin{table}[!htbp]
\caption{\textbf{Batch 1 at 1k/8k.} Error of the methods trained on InferenceX and of WattGPU as its paper describes it, on runs with 1k-token prompts and 8k-token outputs, at concurrency 1, 8 and 64, measured after the rest of batch 1 was scored. Median TPOT error in percent, with the lowest of the four in bold; Overestimated is the fraction of the correction hybrid's predictions above the measured value.}\label{tab:longout}
\begin{center}
\small
\begin{tabular}{llrrrrrr}
\toprule
& & & \textbf{Correction} & \textbf{Calibrated} & & \textbf{Roofline} & \\
\textbf{GPU} & \textbf{Model} & \textbf{Runs} & \textbf{hybrid} & \textbf{roofline} & \textbf{WattGPU} & \textbf{TPOT} & \textbf{Overestimated} \\
\midrule
\multirow{3}{*}{A100, RTX A6000} & Llama 3.3 70B & 9 & \textbf{10.8} & 14.1 & 51.3 & 49.6 & 44\% \\
 & Gemma 4 26B & 12 & \textbf{36.9} & 42.1 & 45.2 & 39.3 & 100\% \\
 & Qwen3.5-9B & 18 & 39.8 & 48.7 & \textbf{37.4} & 41.1 & 94\% \\
\midrule
\multirow{3}{*}{RTX PRO 6000} & Llama 3.3 70B & 3 & 28.0 & 38.2 & 58.0 & \textbf{16.3} & 67\% \\
 & Gemma 4 26B & 3 & 77.8 & 93.3 & 29.5 & \textbf{15.9} & 100\% \\
 & Qwen3.5-9B & 3 & 57.2 & 59.1 & \textbf{16.1} & 21.4 & 100\% \\
\bottomrule
\end{tabular}
\end{center}
\end{table}

\section{Choice of the calibration run}\label{app:calrun}
The one-run setting uses the 1k/1k run at concurrency 8, fixed during batch 2, before any one-run prediction on its runs. When each measured setting serves in turn as the calibration run of the roofline TPOT, the setting we use is within 1.5 points of the best one on batches 2 to 4, and 2.5 points from it on batch 5 (Table~\ref{tab:calrun}). On batches 2 to 4, the 1k/1k run at concurrency 64 calibrates less well than the 1k/1k run at concurrency 8. So does the 8k/1k run at concurrency 64 on batches 2 and 4, while on batch 3 the two are comparable. Runs also carry over poorly to another GPU count (Table~\ref{tab:calcount}). On two and four H100 SXM, the roofline TPOT rescaled by a run on one GPU has a median error of 26\%, against 6.2\% with a run at the same GPU count. The correction hybrid trained on InferenceX is also less accurate with a run on one GPU. The hybrid trained with batches 1 and 2 shows no significant difference, though its error is 5.8 points higher (95\% interval 4.3 points lower to 10.2 points higher). On these runs, a calibration run should therefore match the GPU count of the target.

\begin{table}[!htbp]
\caption{\textbf{Choice of the calibration run.} Median TPOT error in percent (90th percentile) of the roofline TPOT rescaled by one measured run, with each measured setting used in turn as that run, on the other main runs of the same GPU, GPU count, model and engine. The blind tests use 1k/1k at concurrency 8, fixed during batch 2; this comparison was computed after the tests, from their saved predictions. The scored runs include the second calibration run of the two-run setting, so cells differ slightly from the blind-test tables. Bold marks the lowest median in each column.}\label{tab:calrun}
\begin{center}
\small
\begin{tabular}{llrrrr}
\toprule
\textbf{Lengths} & \textbf{Concurrency} & \textbf{Batch 2} & \textbf{Batch 3} & \textbf{Batch 4} & \textbf{Batch 5} \\
\midrule
1k/1k & 1 & 5.3 (41) & \textbf{4.8} (16) & \textbf{4.4} (131) & 5.0 (129) \\
1k/1k & 8 & 4.3 (25) & 5.4 (20) & 4.7 (31) & 6.7 (52) \\
1k/1k & 64 & 9.0 (29) & 11.8 (37) & 15.1 (36) & 5.6 (61) \\
8k/1k & 2 & \textbf{4.0} (33) & 5.3 (17) & 4.6 (135) & \textbf{4.3} (136) \\
8k/1k & 16 & 4.7 (22) & 6.6 (20) & 5.1 (26) & 6.1 (54) \\
8k/1k & 64 & 6.3 (29) & 6.6 (18) & 7.5 (25) & 8.9 (58) \\
1k/8k & 8 & 5.1 (41) & 16.4 (99) & 6.5 (54) & 5.2 (48) \\
\bottomrule
\end{tabular}
\end{center}
\end{table}

\begin{table}[!htbp]
\caption{\textbf{A calibration run at another GPU count.} Median TPOT error in percent (90th percentile) on the 20 check runs of batch 4 on two and four H100 SXM, with no run, with the 1k/1k run at concurrency 8 at the same GPU count, and with that setting measured on one H100 SXM. IX and IX+B as in Table~\ref{tab:main}.}\label{tab:calcount}
\begin{center}
\small
\begin{tabular}{lrrr}
\toprule
\textbf{Method} & \textbf{No run} & \textbf{Run at the same GPU count} & \textbf{Run on one GPU} \\
\midrule
Roofline TPOT & 40.8 (77) & 6.2 (58) & 25.6 (73) \\
Correction hybrid, IX & 20.6 (34) & 7.2 (21) & 14.9 (39) \\
Correction hybrid, IX+B & 14.7 (34) & 10.9 (22) & 16.7 (38) \\
\bottomrule
\end{tabular}
\end{center}
\end{table}

\section{Training with ServeRoofline-Bench, scored on InferenceX}\label{app:ixcheck}
This comparison, fixed after batch 3 was scored, tests whether adding batches 1 and 2 to training changes the correction hybrid's accuracy where the target resembles InferenceX. Each fold of the six hold-out levels is fitted twice, on InferenceX alone and with batches 1 and 2, and both fits are scored on the same held-out InferenceX runs (Table~\ref{tab:ixcheck}). Our runs of a held-out GPU, family, model or design leave training too. The fits on InferenceX alone reproduce the cross-validated predictions of Table~\ref{tab:results}.

\begin{table}[!htbp]
\caption{\textbf{Our runs in training, scored on InferenceX.} Correction hybrid's median TPOT error on held-out InferenceX runs at each hold-out level, trained on InferenceX alone and with batches 1 and 2, and the difference in points with a 95\% interval resampling whole concurrency curves; a negative difference favours training with our runs.}\label{tab:ixcheck}
\begin{center}
\small
\begin{tabular}{lrrrr}
\toprule
\textbf{Level} & \textbf{Runs} & \textbf{InferenceX alone} & \textbf{With batches 1 and 2} & \textbf{Difference} \\
\midrule
Near GPU & 3,286 & 11.7 & 11.3 & $-$0.3 ($-$1.1 to +0.3) \\
GPU family & 3,286 & 19.7 & 18.1 & $-$1.7 ($-$2.9 to $-$0.4) \\
Newer generation & 2,188 & 25.4 & 28.1 & +2.7 (+0.7 to +4.2) \\
Model & 3,286 & 22.3 & 21.3 & $-$0.9 ($-$2.2 to +0.1) \\
Attention design & 3,286 & 24.7 & 22.9 & $-$1.8 ($-$3.1 to $-$0.7) \\
Both & 3,286 & 27.5 & 23.5 & $-$3.9 ($-$5.8 to $-$2.2) \\
\bottomrule
\end{tabular}
\end{center}
\end{table}

\section{First-token time, end-to-end latency and throughput}\label{app:ttft}
Our methods predict TPOT. As a secondary result, we also scored the median time to the first token (TTFT), the median end-to-end latency (E2EL) and output throughput, on the same folds and test runs. The TTFT floor is the time to prefill one prompt of the run's mean length alone at peak speed, and no measured TTFT falls below it. We fit a correction hybrid for TTFT, with the settings of the TPOT hybrid, on the log ratio of measured TTFT to this floor. Its features are those of the TPOT hybrid, with the floor in place of the roofline TPOT and the ratio of concurrency to running batch added, and its estimate is capped below at the floor. Each method's E2EL is its TTFT plus its own TPOT prediction times the mean output length less one.

In cross-validation, the TTFT hybrid has a median error of 26\% at the near-GPU level and 57\% at the hardest level, against 90\% for the floor alone at the near-GPU level. On runs whose concurrency exceeds the running batch, so that requests wait to be admitted, every method's median TTFT error exceeds 66\%. E2EL depends mostly on decode, and the hybrid's median E2EL error is 12\% at the near-GPU level and 28\% at the hardest level. In the blind tests, rescaling the floor by one measured run gives a median TTFT error of 10\% and 15\% on the 1k-prompt runs of batches 1 and 2, and 30\% or more on the 8k-prompt runs of batches 1 to 3. The predictions behind these figures are released with the other results.

\paragraph{Output throughput.} We derive each method's output throughput per GPU from its predicted TPOT, as the smaller of the concurrency and the predicted running batch, divided by the predicted TPOT and the number of GPUs. Nothing is refitted. Applied to the measured TPOT, this formula has a median error of 3.3 to 6.2\% on each test, which is the error a perfect TPOT estimate would still have (Table~\ref{tab:throughput}). On the 8k/1k runs at concurrency 64, where the KV cache often holds fewer requests than the concurrency, it is 3.0 to 7.1\%. With one measured run, the roofline TPOT gives a median throughput error of 2.0 to 5.8\% on every NVIDIA blind test, at most 0.6 points above its TPOT error. Without a run, throughput error depends on the direction of the TPOT error. A TPOT predicted too fast overstates throughput without limit, while one predicted too slow understates it by less than 100\%. The roofline TPOT predicts runs faster than measured, and its median throughput error is 232.0\% at the near-GPU level, against 68.5\% for TPOT. The correction hybrid trained on InferenceX predicts them slower, and its throughput error on batch 3 is 35.6\%, against 63.0\% for TPOT. We therefore compare methods by TPOT error.

\begin{table}[!htbp]
\caption{\textbf{Output throughput derived from TPOT.} Median error in percent of output throughput per GPU, derived from each method's predicted TPOT as the smaller of the concurrency and the predicted running batch, over the predicted TPOT and the number of GPUs, with the median TPOT error on the same runs in parentheses. The floor applies the formula to the measured TPOT. The first six rows are cross-validation on InferenceX by hold-out level, and the others the blind tests of Table~\ref{tab:main}. The hybrid is the correction hybrid, trained on InferenceX (IX) or with batches 1 and 2 (IX+B). The lower panel holds the 8k/1k runs at concurrency 64, which only cross-validation and batches 1 and 2 include. Dashes mark scores the protocol does not give.}\label{tab:throughput}
\begin{center}
\small
\resizebox{\linewidth}{!}{%
\begin{tabular}{lrrrrrr}
\toprule
& & \textbf{Roofline} & \textbf{Calibrated} & \textbf{Hybrid} & \textbf{Hybrid} & \textbf{Roofline TPOT,} \\
\textbf{Test} & \textbf{Floor} & \textbf{TPOT} & \textbf{roofline} & \textbf{IX} & \textbf{IX+B} & \textbf{one run} \\
\midrule
Near GPU & 3.7 & 232.0 (68.5) & 21.0 (24.4) & 12.1 (11.7) & -- & 31.6 (32.4) \\
GPU family & 3.7 & 232.0 (68.5) & 22.1 (26.4) & 16.6 (19.7) & -- & 31.6 (32.4) \\
Newer generation & 3.9 & 214.3 (66.8) & 25.4 (32.9) & 20.9 (25.4) & -- & 33.6 (34.3) \\
Model & 3.7 & 232.0 (68.5) & 22.8 (23.6) & 22.0 (22.3) & -- & -- \\
Attention design & 3.7 & 232.0 (68.5) & 22.8 (25.7) & 23.8 (24.7) & -- & -- \\
Both & 3.7 & 232.0 (68.5) & 26.3 (28.7) & 25.1 (27.5) & -- & -- \\
\midrule
Batch 1 & 5.2 & 69.0 (37.0) & 25.4 (41.3) & 26.3 (41.8) & -- & -- \\
Batch 2 & 4.3 & 41.4 (25.6) & 28.3 (46.9) & 27.9 (40.8) & -- & 4.4 (3.8) \\
Batch 3 & 6.2 & 26.8 (17.6) & 28.8 (53.0) & 35.6 (63.0) & 6.9 (11.5) & 5.8 (5.5) \\
Batch 4, new model families & 3.9 & 38.0 (25.3) & 26.9 (43.6) & 34.5 (55.5) & 7.7 (10.4) & 3.1 (3.8) \\
Batch 4, two and four H100 SXM & 4.5 & 77.1 (40.8) & 28.8 (47.8) & 17.2 (20.6) & 16.5 (14.7) & 5.0 (6.2) \\
Batch 4, MI350X, default kernels & 3.3 & 331.2 (75.4) & 39.3 (51.9) & 25.1 (23.9) & 26.3 (24.4) & 22.8 (23.3) \\
Batch 4, MI350X, AITER kernels & 3.7 & 134.9 (55.9) & 38.0 (70.1) & 26.7 (44.7) & 17.0 (22.4) & 14.7 (21.7) \\
Batch 5, SGLang & 5.5 & 49.9 (29.3) & 39.4 (80.8) & 30.1 (46.3) & 8.6 (3.1) & 2.9 (4.2) \\
Batch 5, vLLM & 4.7 & 43.7 (27.1) & 38.1 (66.2) & 29.7 (47.5) & -- & 2.0 (6.7) \\
\midrule
\multicolumn{7}{l}{\textit{8k/1k at concurrency 64}} \\
Near GPU & 3.0 & 165.5 (59.5) & 26.9 (30.6) & 12.9 (12.7) & -- & 27.0 (36.5) \\
GPU family & 3.0 & 165.5 (59.5) & 27.1 (29.1) & 17.0 (22.7) & -- & 27.0 (36.5) \\
Newer generation & 3.1 & 149.9 (58.0) & 23.1 (33.1) & 20.7 (27.9) & -- & 30.2 (41.7) \\
Model & 3.0 & 165.5 (59.5) & 23.2 (26.6) & 21.3 (22.4) & -- & -- \\
Attention design & 3.0 & 165.5 (59.5) & 25.4 (29.8) & 23.2 (26.0) & -- & -- \\
Both & 3.0 & 165.5 (59.5) & 29.1 (32.6) & 23.2 (29.0) & -- & -- \\
Batch 1 & 3.9 & 92.4 (46.1) & 13.5 (29.6) & 31.0 (45.4) & -- & -- \\
Batch 2 & 7.1 & 45.4 (26.3) & 17.7 (35.9) & 24.7 (42.3) & -- & 21.1 (7.4) \\
\bottomrule
\end{tabular}}
\end{center}
\end{table}

\section{Supporting tables}\label{app:tables}
This appendix holds tables that support statements in the main text: cross-validated error by model, GPU and engine (Table~\ref{tab:groups}), mean error by level (Table~\ref{tab:mean}), intervals for naming the faster GPU (Table~\ref{tab:lead}), the baselines on batch 2 (Table~\ref{tab:secondbase}) and choosing a deployment on our runs (Table~\ref{tab:decisions}).

\begin{table}[!htbp]
\caption{\textbf{Error by model, GPU and engine.} Median TPOT error of the correction hybrid with only the GPU held out, as percentages, by model, GPU and engine. Groups overlap.}\label{tab:groups}
\begin{center}
\small
\begin{tabular}{llrrr}
\toprule
\textbf{Group} & \textbf{Member} & \textbf{Median} & \textbf{90th percentile} & \textbf{Runs} \\
\midrule
Model & GLM-5 & 8.8 & 38 & 136 \\
Model & Llama 3.3 70B & 9.4 & 25 & 681 \\
Model & MiniMax-M2.5 & 9.9 & 29 & 409 \\
Model & MiniMax-M3 & 10.0 & 31 & 446 \\
Model & DeepSeek-R1 & 11.7 & 51 & 286 \\
Model & Kimi-K2.5 & 11.9 & 74 & 246 \\
Model & Qwen3.5-397B & 12.3 & 29 & 350 \\
Model & DeepSeek-V4-Pro & 15.7 & 52 & 303 \\
Model & GLM-5.1 & 16.5 & 33 & 34 \\
Model & gpt-oss-120b & 22.2 & 58 & 395 \\
\midrule
GPU & B200 & 7.9 & 24 & 907 \\
GPU & B300 & 8.4 & 25 & 417 \\
GPU & H100 & 9.8 & 28 & 156 \\
GPU & MI300X & 11.2 & 37 & 230 \\
GPU & H200 & 13.6 & 38 & 450 \\
GPU & MI325X & 13.8 & 36 & 262 \\
GPU & MI355X & 22.0 & 64 & 864 \\
\midrule
Engine & vLLM & 10.3 & 37 & 1,818 \\
Engine & SGLang & 11.2 & 36 & 657 \\
Engine & TensorRT-LLM & 12.1 & 40 & 474 \\
Engine & ATOM & 22.5 & 63 & 337 \\
\bottomrule
\end{tabular}
\end{center}
\end{table}

\begin{table}[!htbp]
\caption{\textbf{Mean error by hold-out level.} Mean absolute percentage error of TPOT in cross-validation, with the median of Table~\ref{tab:results} in parentheses. Bold marks the lowest mean at each level. All values are percentages.}\label{tab:mean}
\begin{center}
\small
\begin{tabular}{lrrrrr}
\toprule
\textbf{Level} & \textbf{Correction hybrid} & \textbf{Calibrated roofline} & \textbf{Direct hybrid} & \textbf{Boosting} & \textbf{Roofline TPOT} \\
\midrule
Near GPU & 17.8 (11.7) & 31.0 (24.4) & 19.4 (12.4) & \textbf{17.5} (11.7) & 67.0 (68.5) \\
GPU family & \textbf{26.7} (19.7) & 34.4 (26.4) & 28.3 (22.1) & 30.2 (24.4) & 67.0 (68.5) \\
Newer generation & \textbf{38.6} (25.4) & 58.0 (32.9) & 43.5 (31.6) & 58.4 (36.1) & 66.0 (66.8) \\
Model & \textbf{29.2} (22.3) & 29.6 (23.6) & 30.6 (21.8) & 39.0 (28.8) & 67.0 (68.5) \\
Attention design & \textbf{30.7} (24.7) & 32.6 (25.7) & 31.7 (24.1) & 39.0 (28.3) & 67.0 (68.5) \\
Both & \textbf{35.9} (27.5) & 38.1 (28.7) & 40.1 (28.3) & 50.9 (34.0) & 67.0 (68.5) \\
\bottomrule
\end{tabular}
\end{center}
\end{table}

\begin{table}[!htbp]
\caption{\textbf{Lead over the rule.} Correction hybrid's lead over the spec-sheet rule in Table~\ref{tab:comparison}, in points, with 95\% intervals from resampling groups of runs with the same model, engine, precision, lengths and GPU layout.}\label{tab:lead}
\begin{center}
\begin{tabular}{lrr}
\toprule
\textbf{Level} & \textbf{Same vendor} & \textbf{Cross vendor} \\
\midrule
Near GPU & -2.0 (-4.3 to +0.3) & +46.2 (+41.2 to +51.7) \\
GPU family & -13.6 (-20.1 to -7.7) & +27.6 (+21.9 to +34.3) \\
Newer generation & +92.9 (+72.7 to +100.0) & +100.0 (+100.0 to +100.0) \\
Model & +1.5 (-0.3 to +3.7) & +44.1 (+39.1 to +49.4) \\
Attention design & +0.7 (-1.6 to +3.3) & +44.0 (+39.1 to +49.6) \\
Both & -9.4 (-14.5 to -4.5) & +30.4 (+24.8 to +36.8) \\
\bottomrule
\end{tabular}
\end{center}
\end{table}

\begin{table}[!htbp]
\caption{\textbf{Baselines on batch 2.} Each baseline is compared with our methods on exactly the runs it covers. GenZ covers the two Llama models, and bandwidth scaling the settings measured on A100 in batch 1. Median TPOT error in percent, with 90th and 99th percentiles, and the fraction of runs overestimated. Bold marks the lowest median in each group.}\label{tab:secondbase}
\begin{center}
\small
\begin{tabular}{llrrrr}
\toprule
\textbf{Runs} & \textbf{Method} & \textbf{Median} & \textbf{90th} & \textbf{99th} & \textbf{Overestimated} \\
\midrule
\multirow{5}{*}{46} & GenZ & 34.1 & 45 & 53 & 0\% \\
 & GenZ, scaled & 59.8 & 83 & 94 & 100\% \\
 & Correction hybrid & 40.7 & 56 & 73 & 89\% \\
 & Calibrated roofline & 45.2 & 89 & 93 & 98\% \\
 & Roofline TPOT & \textbf{26.5} & 38 & 47 & 0\% \\
\midrule
\multirow{4}{*}{84} & Bandwidth scaling & \textbf{14.6} & 70 & 441 & 80\% \\
 & Correction hybrid & 36.7 & 58 & 67 & 92\% \\
 & Calibrated roofline & 50.5 & 86 & 111 & 98\% \\
 & Roofline TPOT & 30.9 & 45 & 65 & 6\% \\
\bottomrule
\end{tabular}
\end{center}
\end{table}

\begin{table}[!htbp]
\caption{\textbf{Choosing a deployment on our runs.} Fraction of pairs in which each method names the faster deployment, for measured main runs of batches 1 to 3 that share model, lengths and concurrency but differ in GPU type or GPU count. Pairs within 5\% are dropped as ties, since a setting's repeats differ from its main run by up to 4.4\%. The spec-sheet rule picks the deployment with the higher memory bandwidth times GPU count, and breaks ties by peak speed times GPU count. For gaps of 5 to 20\%, the 95\% intervals, resampling groups of model, lengths and concurrency, overlap for every method. With different GPU counts and gaps above 20\%, the calibrated roofline's interval lies above those of the other three.}\label{tab:decisions}
\begin{center}
\small
\begin{tabular}{llrrrrr}
\toprule
\textbf{GPU count} & \textbf{Measured gap} & \textbf{Pairs} & \textbf{Correction hybrid} & \textbf{Calibrated roofline} & \textbf{Roofline TPOT} & \textbf{Spec-sheet rule} \\
\midrule
Same & 5 to 20\% & 53 & 79\% & 79\% & 79\% & 74\% \\
 & Above 20\% & 521 & 100\% & 100\% & 100\% & 98\% \\
Different & 5 to 20\% & 132 & 69\% & 68\% & 64\% & 64\% \\
 & Above 20\% & 632 & 92\% & 98\% & 92\% & 90\% \\
\bottomrule
\end{tabular}
\end{center}
\end{table}

\end{document}